\documentclass[journal=jacsat,manuscript=article]{achemso}
\usepackage{chemformula} 
\usepackage[T1]{fontenc} 

\usepackage{subcaption}
\usepackage{graphicx}
\usepackage{float}
\usepackage{amsfonts}
\usepackage{gensymb}
\usepackage{microtype}
\usepackage{tabularx}
\usepackage{array}
\usepackage{lmodern}

\usepackage{xr}
\author{Vikas Tiwari}
\email{tvikas282@gmail.com}
\affiliation[Italian Institute of Technology]
{Atomistic Simulations, Italian Institute of Technology, Via Enrico Melen 83, Genoa GE 16153, Italy}

\author{Rishu}
\affiliation[Indian Institute of Technology Delhi]
{Department of Chemistry, Indian Institute of Technology Delhi, 
Hauz Khas, New Delhi 110016, India}

\author{Vishwas Tiwari}
\affiliation[Paderborn University]
{Department of Chemistry, Paderborn University, Warburger Strasse 100, 33098 Paderborn, Germany}

\author{Tarak Karmakar}
\email{tkarmakar@chemistry.iitd.ac.in}
\affiliation[Indian Institute of Technology Delhi]
{Department of Chemistry, Indian Institute of Technology Delhi, 
Hauz Khas, New Delhi 110016, India}

\title[An \textsf{achemso} demo]
{MACE-MPC: A Transferable Machine-Learning Interatomic Potential for Monolayer-Protected Metal Nanoclusters}

\keywords{American Chemical Society, \LaTeX}

\begin{document}


\begin{abstract} 

Monolayer-protected metal nanoclusters exhibit diverse structural and
functional properties, yet their chemical complexity and limited reference data
hinder the development of transferable machine-learning interatomic potentials.
Here we introduce MACE-MPC, a transferable short-range machine-learning
potential trained on a chemically diverse dataset of Au-, Ag- and Cu-based
nanoclusters, heterometallic compositions, and diverse ligand chemistries.
Reference configurations were generated with an active-learning workflow that
combines machine-learning molecular dynamics with locality-sensitive-hashing
selection of structurally distinct configurations. On a held-out test set
comprising 98 MPCs, MACE-MPC achieves composition-specific energy and force
mean absolute errors of 1.08--2.00 meV atom$^{-1}$ and 16.47--26.80 meV
\AA$^{-1}$, respectively. Geometry optimization of 676 experimental MPCs
demonstrates transferability from predominantly ligand-truncated training
configurations to fully ligated nanoclusters, with metal-core root-mean-square
deviations below 0.5 \AA{} for most structures. Benchmarking against existing
MACE foundation models demonstrates improved predictive accuracy, while
comparisons with {\em ab initio} molecular dynamics simulations reveal good
agreement in local metal–ligand coordination environments. Furthermore,
temperature-dependent simulations and enhanced-sampling calculations of
nanocluster dimerization illustrate the applicability of MACE-MPC beyond
equilibrium structures. MACE-MPC provides a computationally efficient framework
for investigating the structural dynamics of chemically diverse
ligand-protected metal nanoclusters over extended timescales.

\end{abstract}

\section{Introduction}
Monolayer-protected metal nanoclusters (MPCs) represent a distinct class of
materials that bridge the gap between molecules and bulk
metals.\cite{chakraborty2017atomically} Unlike conventional nanoparticles, MPCs
possess atomically precise structures with well-defined molecular formulas,
enabling direct correlations between atomic structure and physicochemical
properties. Because even a single-atom substitution, a change in ligand
chemistry, or a subtle structural distortion can substantially modify their
electronic structure and stability, atomically resolved theoretical modeling
plays a central role in understanding and rationally designing these
materials.\cite{jin2016atomically}

Density functional theory (DFT) has become the method of choice for
investigating the electronic structure and energetics of MPCs, while \textit{ab
initio} molecular dynamics (AIMD) provides detailed insights into their
finite-temperature structural fluctuations, ligand dynamics, metal-ligand
interactions, and reaction mechanisms.\cite{tang2018insights, liu2024mechanism,
tiwari2025modeling} Despite their predictive accuracy, first-principles methods
remain computationally expensive, restricting simulations to systems containing
only a few hundred atoms and timescales of tens of
picoseconds.\cite{malola2021prospects} Consequently, many experimentally
relevant phenomena--including ligand exchange, structural rearrangements,
thermal stability, solvent effects, and rare-event processes--remain
inaccessible to routine AIMD simulations.\cite{matus2023understanding}

Classical empirical force fields, in contrast, provide a computationally
efficient alternative by extending simulations to nanosecond or even
microsecond timescales. However, their applicability to MPCs is inherently
limited. Unlike bulk metals, the bonding in MPCs arises from a delicate
interplay between metallic bonding, covalent metal-ligand interactions,
relativistic effects, and electronic shell
stabilization.\cite{qian2024molecular} Capturing these competing interactions
using fixed analytical functional forms is challenging, often resulting in
insufficient accuracy for predicting subtle energetic differences between
competing isomers, ligand rearrangements, or reaction pathways. Furthermore,
empirical force fields are typically difficult to transfer across chemically
diverse nanoclusters. For example, the empirical force field developed by
Pohjolainen \textit{et al.} for Au-thiolate nanoclusters was parameterized for
selected Au cluster sizes and cannot be readily extended to different metals
and dopants.\cite{pohjolainen2016unified} Although this force field has been
successfully employed in several of our previous
studies,\cite{tiwari2023insights, tiwari2023understanding, tiwari2024molecular,
bhattacharyya2024electrostatic, yadav2025multiscale, mondal2025insights,
mondal2025unveiling} its applicability remains restricted to the systems for
which it was originally developed.

Machine-learned interatomic potentials (MLIPs) have emerged as a
computationally efficient alternative by combining near-DFT accuracy with
better computational efficiency.\cite{behler2007generalized} Over the past
decade, advances in graph neural networks and equivariant message-passing
architectures have enabled MLIPs to accurately describe increasingly complex
materials while preserving rotational and translational symmetries. Models such
as Deep Potential\cite{zhang2018deep, zeng2023deepmd, zeng2025deepmd},
NequIP,\cite{batzner20223} Allegro\cite{musaelian2023learning}, and
MACE\cite{batatia2022mace} have demonstrated remarkable accuracy for molecular
systems, bulk crystals, surfaces, defects, and catalytic materials, enabling
molecular dynamics simulations over previously inaccessible length and time
scales.

\begin{figure}[!htbp]
    \centering
    \includegraphics[width=160mm]{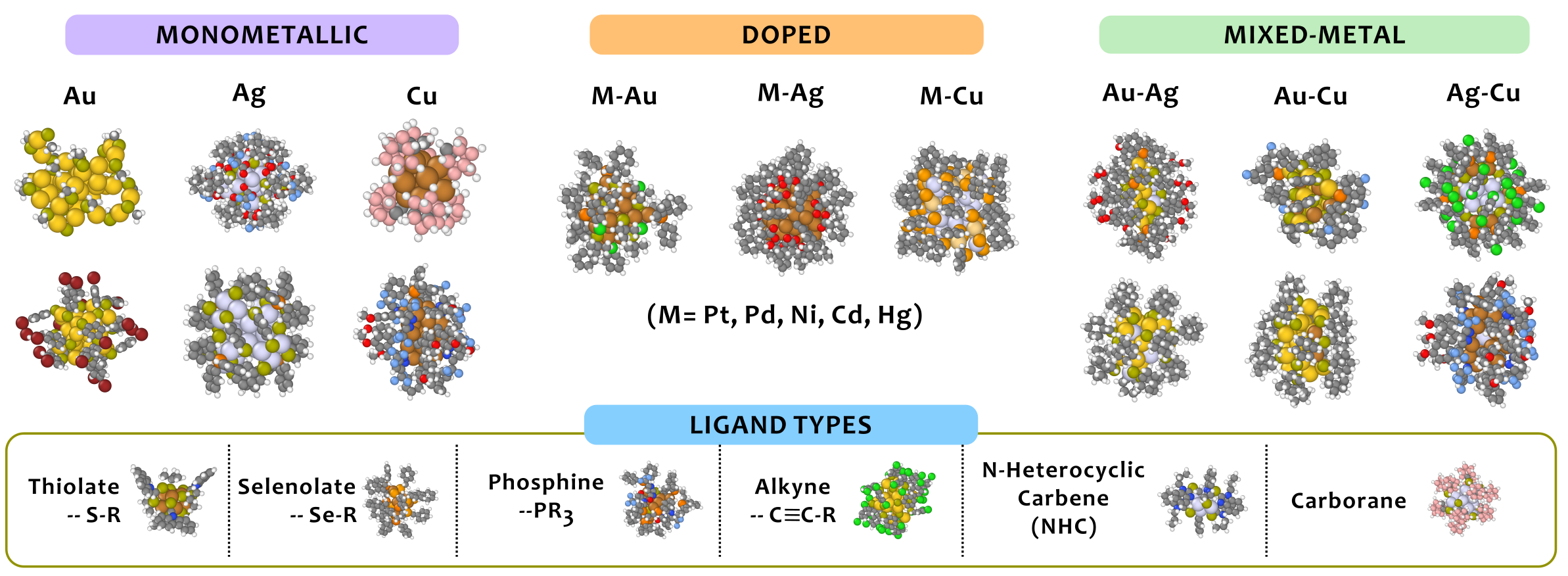}
    \caption{Representative structures used in the MACE-MPC training dataset,
encompassing monometallic, mixed-metal, and metal-doped nanoclusters with
diverse ligand chemistries.} \label{fig:data_diversity}
\end{figure}

These developments have also stimulated the application of MLIPs to
MPCs.\cite{jager2018machine, panapitiya2018machine, mastracco2022chemistry,
jager2020efficient, tang2024discovering, ghosh2022understanding,
zeni2018building, mastracco2023beyond, bharadwaj2025machine,
pihlajamaki2020monte, wang2021deep, mccandler2024gold, banik2024development,
tiwari2025atomistic, sabooni2025thermal, mccandler2026dynamic} Recent studies
have reported of highly accurate MLIPs, including transferable Gaussian
process-based force fields for gold--thiolate nanoclusters, deep-learning
potentials for structural reconstruction and ligand desorption in Ag-based
nanoclusters, and atomic cluster expansion potentials for investigating
nanocluster dynamics and coalescence.\cite{mccandler2024gold,
tiwari2025atomistic, sabooni2025thermal, sun2025capturing, sabooni2026machine,
wang2025gaussian} Despite these advances, existing MLIPs predominantly focus on
particular metal--ligand chemistries or specific families of nanoclusters. The
development of a unified interatomic potential covering diverse metallic
compositions, dopants, ligand families, and coordination environments remains a
considerable challenge.\cite{mo2025advances}

Recently, the emergence of foundation MLIPs has suggested a possible route
toward overcoming these limitations.\cite{yuan2026foundation} Models such as
CHGNet,\cite{deng2023chgnet} MACE,\cite{batatia2022mace, banik2024development}
MatterSim,\cite{yang2024mattersim} and SevenNet\cite{park2024scalable} are
trained on millions of configurations spanning broad regions of chemical space
and exhibit transferability across a wide variety of crystalline materials,
molecular systems, and inorganic compounds. Nevertheless, MPC-specific chemical
environments are expected to be underrepresented in these large-scale training
datasets, primarily owing to the scarcity of high-quality DFT reference data
for such systems. Consequently, the applicability of existing foundation models
to MPCs remains relatively unexplored. These considerations highlight the gap
between the broad chemical coverage of general-purpose foundation models and
the specialized requirements of MPCs.

Here, we introduce MACE-MPC, a domain-specific equivariant machine-learning
interatomic potential designed to describe chemically diverse MPCs. By
combining experimentally resolved and theoretically generated nanocluster
structures with iterative molecular dynamics sampling and
locality-sensitive-hashing-based configuration selection, we construct a
diverse DFT reference dataset covering different metal compositions, dopants,
and ligand families (Figure \ref{fig:data_diversity} and Table
\ref{si:tab:dataset_distribution}). We assess the predictive accuracy of
MACE-MPC on held-out nanoclusters, benchmark its performance against existing
MACE foundation models, and investigate its structural transferability from
ligand-truncated configurations to fully ligated experimental structures.
Finally, we demonstrate its applicability to long-timescale molecular dynamics
and enhanced-sampling simulations.

\section{Results and Discussion}
\subsection{Model development and validation}

\begin{figure}[!htbp]
    \centering
    \includegraphics[width=90mm]{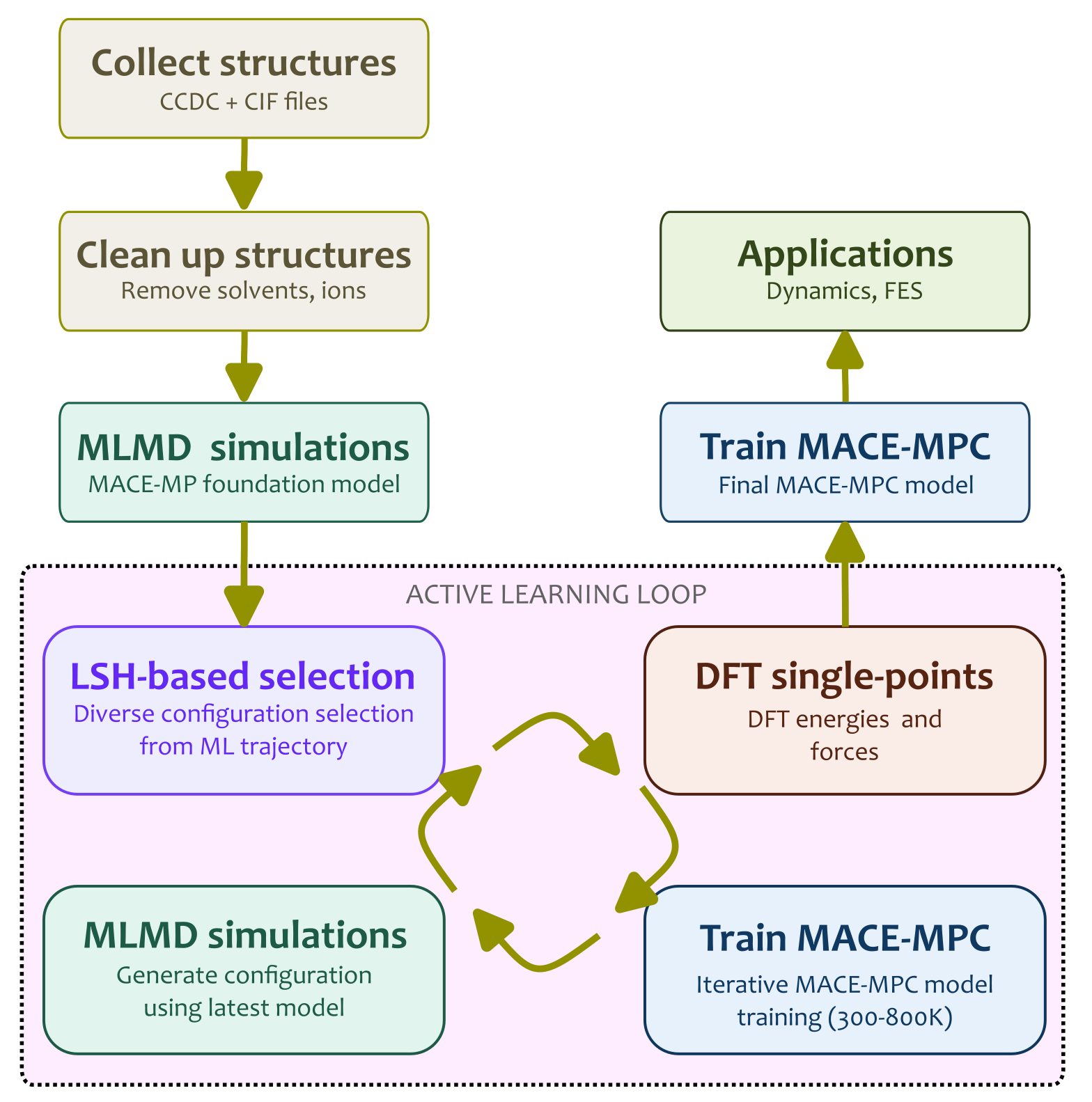}
    \caption{Iterative active-learning workflow employed to construct the
reference dataset and develop the transferable MACE-MPC interatomic potential.}
\label{fig:flowchart}
\end{figure}

Atomically precise nanoclusters exhibit significant structural and chemical
diversity arising from variations in metal composition, dopants, ligand
chemistry, and coordination environments. To address this challenge, we
constructed a chemically diverse dataset beginning with experimentally resolved
crystal structures obtained from the Cambridge Crystallographic Data
Centre\cite{groom2016cambridge} (CCDC) together with theoretically predicted
nanocluster geometries that extend the accessible chemical space beyond
currently synthesized systems (Figure \ref{fig:flowchart}). After removing
solvent molecules, counterions, and crystallographic artifacts, the cleaned
structures were used as starting configurations for machine-learning molecular
dynamics (MLMD) simulations using the pretrained MACE-MP-0/small or MACE-MH-1
foundation model over a temperature range of 300-800 K. Although the foundation
model provided an efficient starting point for configurational sampling,
several MPCs exhibited structural instabilities during the initial MLMD
simulations. For these systems, short AIMD simulations were performed to
generate configurations.

Rather than relying solely on static equilibrium structures, our workflow is
designed to efficiently sample thermally accessible regions of the potential
energy surface. The generated ML trajectories contain a large number of highly
correlated configurations, many of which contribute little additional
information during training. To maximize dataset diversity while minimizing
computationally expensive electronic structure calculations, we employed a
locality-sensitive hashing (LSH)-based configuration selection scheme to
identify structurally distinct configurations from the MLMD
trajectories.\cite{anmol2025locality} Only these representative configurations
were evaluated using single-point DFT calculations to obtain reference energies
and forces. These newly labeled configurations were then used to train the MACE
model.

To further improve transferability, we implemented an iterative refinement
strategy (Figure \ref{fig:flowchart}). The refined model was subsequently
employed to perform additional MLMD simulations for each MPC, generating new
configurations that were filtered using the LSH algorithm before DFT
evaluation. Repeating this active-learning loop progressively expands the
coverage of chemically relevant configuration space while substantially
reducing the number of DFT calculations.

The final dataset encompasses 1,073 distinct MPC identities and 17,143
DFT-labeled configurations, spanning 20 chemical elements. In addition to
monometallic Au, Ag, and Cu nanoclusters, the dataset includes mixed-metal
systems and nanoclusters containing Pt, Pd, Cd, Ni, and Hg dopants. Both
ligand-truncated and fully ligated MPCs were incorporated to balance
computational tractability with chemical diversity. The distributions of
metallic compositions, metal-core sizes, and metal-binding elements are
presented in Figure \ref{si:fig:dataset_diversity}, while the corresponding
dataset statistics are summarized in Table \ref{si:tab:dataset_distribution}.
Further details of dataset construction are provided in the Section 2 of
supporting information.

\begin{figure}[!htbp]
    \centering
    \includegraphics[width=160mm]{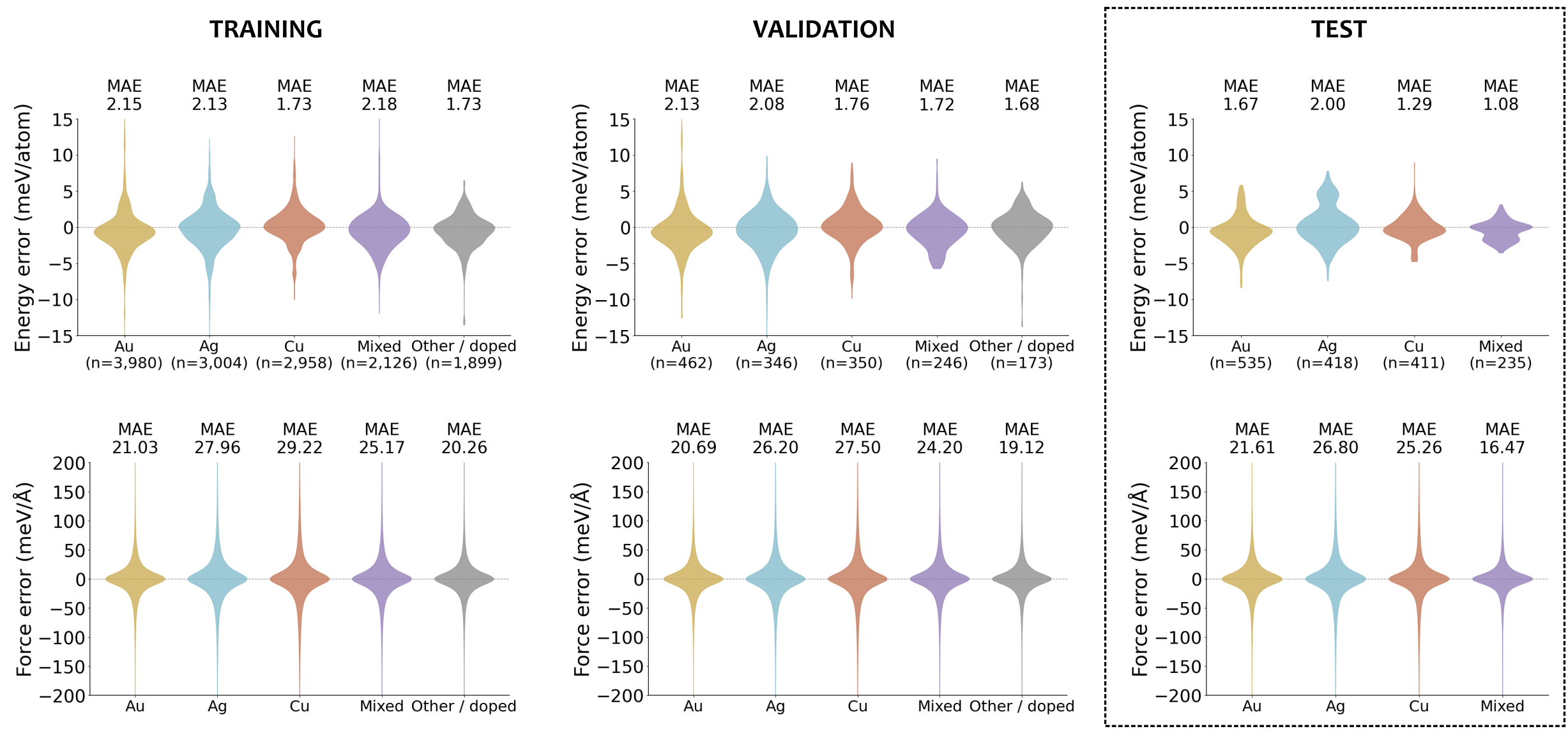}
    \caption{Composition-resolved distributions of signed energy and force
prediction errors for the training, validation, and held-out test datasets. The
corresponding mean absolute errors (MAEs) are indicated above each
distribution.} \label{fig:errors}
\end{figure}

To assess the transferability of MACE-MPC to previously unseen nanocluster
identities, 98 MPCs comprising 1,599 configurations were reserved as a held-out
test set. The test set contains 29 Au, 28 Ag, 27 Cu, and 14 mixed-metal
nanoclusters. MPCs containing Cd, Pd, Pt, Hg, and Ni were excluded from the
test set owing to their comparatively limited representation in the dataset.
The remaining 975 MPCs were used for model development, yielding 13,967
training and 1,577 validation configurations. The predictive performance of
MACE-MPC model across all three datasets is summarized in Figure
\ref{fig:errors}. The model exhibits comparable energy and force errors across
the three datasets, indicating its ability to generalize to unseen
configurations and nanocluster identities within the represented chemical
domain. On the held-out test set, the energy mean absolute errors (MAEs) are
1.67, 2.00, 1.29, and 1.08 meV~atom$^{-1}$ for Au, Ag, Cu, and mixed-metal
MPCs, respectively. The corresponding force MAEs are 21.61, 26.80, 25.26, and
16.47 meV~\AA$^{-1}$. These results demonstrate robust predictive accuracy
across diverse chemical compositions.

Overall, these results demonstrate that the combination of chemically diverse
training data with LSH-based active learning enables the construction of a
transferable machine-learning potential that accurately reproduces DFT energies
and forces across a broad range of MPCs. The low prediction errors and balanced
performance across different metal compositions provide a reliable basis for
the molecular dynamics simulations presented in the following sections.

\subsection{Transferability across nanoclusters}

To assess the transferability of MACE-MPC beyond the ligand-truncated
nanocluster configurations used during training, geometry optimizations were
performed on 676 MPCs obtained from experimental single-crystal X-ray
diffraction (XRD) data. Although ligand-truncated versions of these MPCs were
included in the training dataset, their complete structures with intact ligand
shells were mostly excluded (only representative MPCs with explicit ligands
were included in the training). This provides a systematic assessment of the
ability of MACE-MPC to transfer its learned representation of local atomic
environments to larger and chemically more complex nanoclusters without
explicit training on their complete structures.

\begin{figure}[!htbp]
    \centering
    \includegraphics[width=160mm]{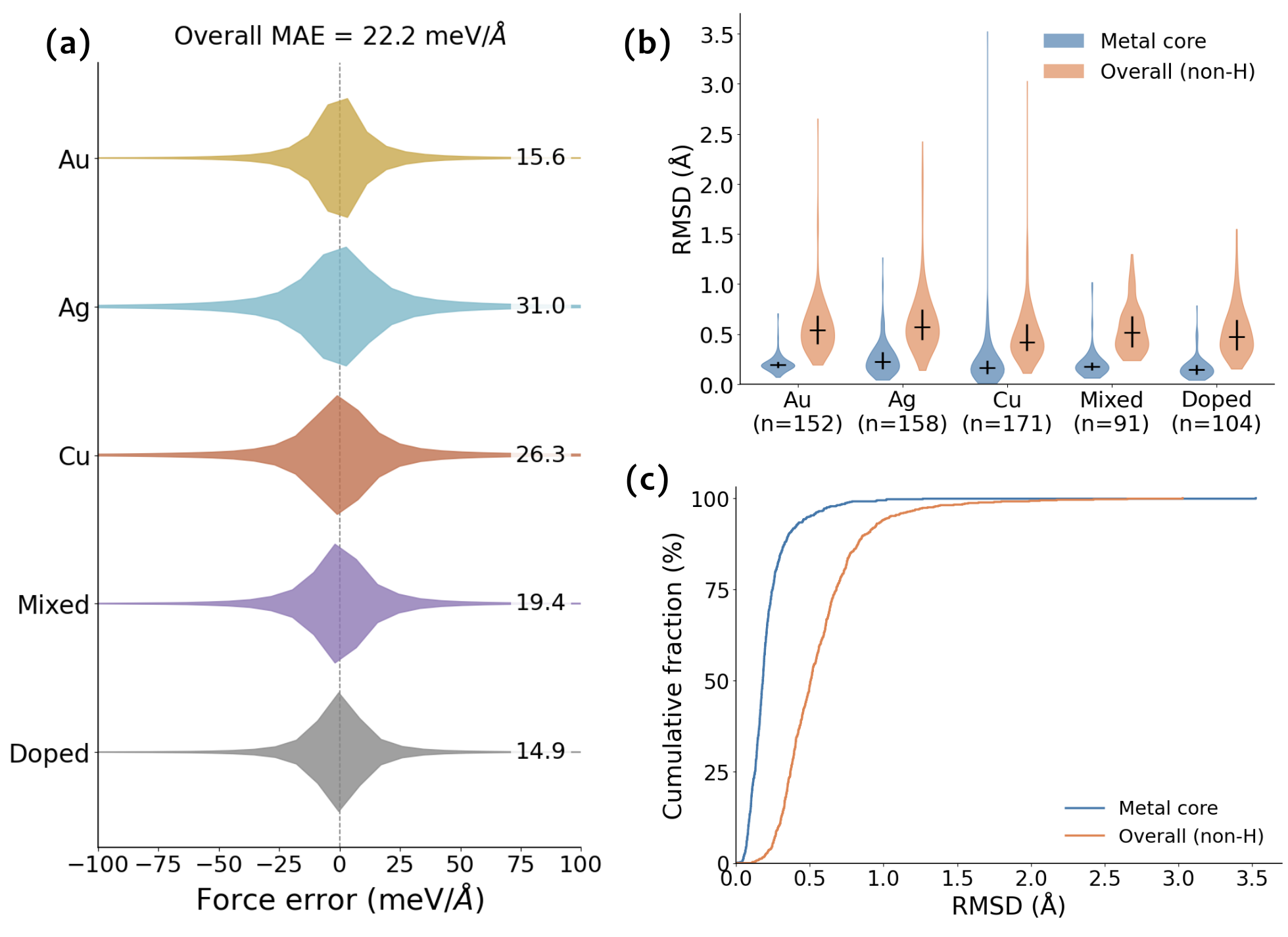}
\caption{Force prediction accuracy and structural fidelity of MACE-MPC: (a)
distributions of signed force errors with composition-specific MAEs, (b)
distributions of metal-core and overall non-hydrogen RMSDs relative to
experimental structures, and (c) corresponding cumulative RMSD distributions.}
\label{fig:rmsd}
\end{figure}

Figure \ref{fig:rmsd}a presents the distributions of force prediction errors
for the evaluated configurations across different metallic compositions.
MACE-MPC achieves an overall force MAE of 22.2 meV~\AA$^{-1}$, with
category-specific values of 15.6, 31.0, 26.3, 19.4, and 14.9 meV~\AA$^{-1}$ for
Au, Ag, Cu, mixed-metal, and doped MPCs, respectively.

The optimized geometries of 676 MPCs were compared with their corresponding
experimental structures using two complementary root-mean-square deviation
(RMSD) descriptors: one considering the metallic framework and the other
considering all non-hydrogen atoms. As shown in Figure \ref{fig:rmsd}b, the
metal-core RMSD distributions remain concentrated at relatively low values
across all five composition categories, whereas the overall RMSD distributions
are broader and shifted toward larger values.

The cumulative distributions in Figure \ref{fig:rmsd}c further demonstrate that
the majority of the optimized MPCs exhibit metal-core RMSDs below 0.5~\AA. The
correlation between the metal-core and overall RMSDs, presented in Figure
\ref{si:fig:rmsd_corr}a, indicates that deviations from the experimental
structures are predominantly associated with rearrangements of the ligand shell
rather than substantial distortion of the metallic framework. Furthermore,
Figure \ref{si:fig:rmsd_corr}b reveals no pronounced systematic increase in
RMSD with the number of metal atoms over the investigated size range.

Deviations from experimental crystal structures should not necessarily be
attributed to inaccuracies in the MLIP, as crystal packing, intermolecular
interactions, flexible ligands and finite-temperature effects can influence
experimental geometries. Structural relaxation of isolated MPCs in the gas
phase may therefore result in deviations from their crystalline counterparts.

\subsection{Benchmarking against MACE foundation models}

To assess the predictive accuracy and transferability of MACE-MPC across
chemically diverse metal nanoclusters, we benchmarked its performance against a
range of publicly available MACE foundation models \cite{batatia2022mace,
batatia2025foundation, schmidt2023machine, barros2026open,
kaplan2025foundational, batatia2025cross}, including MACE-MP-0 (small, medium
and large), MACE-MPA-0, MACE-OMAT-0, MACE-MATPES-0 and MACE-MH-0/1. The
benchmark comprises five representative nanocluster datasets consisting of
diverse configurational space including reactive configurations (Table
\ref{tab:foundation_benchmark}). The Au$_{25}$ and Au$_{13}$Cu$_4$ datasets
were obtained from our previous investigation of ligand exchange
reactions,\cite{narwal2026collective} whereas Au$_{38}$ dataset was obtained
from the work of McCandler et al. on intercluster
reactions.\cite{mccandler2024gold} The remaining Cu$_{15}$ and Ag$_8$Pt$_4$
datasets were generated through MLMD simulations at different temperatures.

\begin{table*}[t]
\centering
\caption{\textbf{Datasets used to benchmark MACE-MPC against general-purpose MACE foundation models.}}
\label{tab:foundation_benchmark}
\renewcommand{\arraystretch}{1.25}
\setlength{\tabcolsep}{4pt}
\small

\begin{tabularx}{\textwidth}{l >{\raggedright\arraybackslash}X c c >{\raggedright\arraybackslash}X}
\hline
\textbf{Dataset} & \textbf{Composition} & \textbf{$N_{\mathrm{atoms}}$} & \textbf{$N_{\mathrm{conf}}$} & \textbf{Chemical feature} \\
\hline

Au$_{25}$ & Au$_{25}$(SMe)$_{18}$ + Et-SH & 124 & 241 & Gas-phase ligand exchange \\

Au$_{38}$ & Au$_{38}$(SMe)$_{24}$ & 158 & 999 & Larger Au core and high-temperature distortions \\

Cu$_{15}$ & Cu$_{15}$H$_6$(dpppe)$_3$(SPh-\textit{p}-Cl)$_9$ & 312 & 88 & Copper hydride cluster with S/P-coordinating ligands \\

Au$_{13}$Cu$_4$ & Au$_{13}$Cu$_4$(PMe$_2$CHNMe)$_4$(SeMe)$_9$ & 126 & 221 & Au--Cu cluster with Se/P-coordinating ligands \\

Ag$_8$Pt$_4$ & Ag$_8$Pt$_4$(alkyne)$_{10}$ & 316 & 100 & Ag--Pt heterometallic interactions and dopant chemistry \\

\hline
\end{tabularx}

\vspace{2mm}
\begin{minipage}{0.95\linewidth}
\footnotesize
dpppe = 1,5-bis(diphenylphosphino)pentane,
alkyne = 4-(but-3-yn-2-yloxy)-2H-pyran-2-one.
\end{minipage}
\end{table*}

\begin{figure}[!htbp]
    \centering
    \includegraphics[width=160mm]{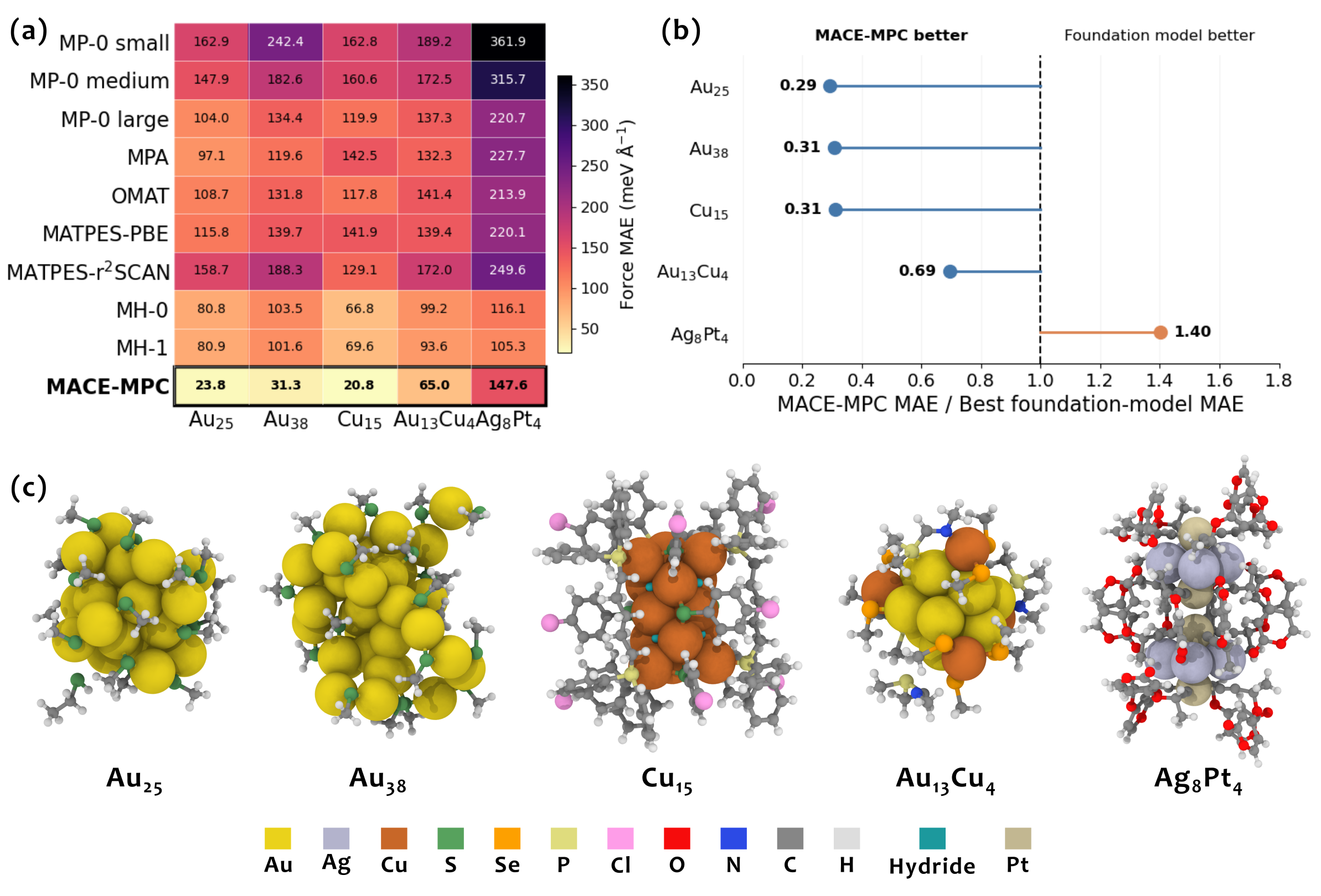}
    \caption{Benchmarking MACE-MPC against general-purpose MACE foundation
models. (a) Heatmap of the force MAE (meV/\AA) obtained with MACE-MPC and the
other MACE foundation models across five nanocluster datasets. (b) Relative
performance of MACE-MPC with respect to the best-performing foundation model,
expressed as the ratio of their force MAEs. The dashed line at a ratio of 1
denotes equal performance; values below 1 indicate improved accuracy of
MACE-MPC. (c) Representative structures of the Au${25}$, Au${38}$, Cu${15}$,
Au${13}$Cu$_4$ and Ag$_8$Pt$_4$ nanoclusters.} \label{fig:mace_compare}
\end{figure}

Figure \ref{fig:mace_compare}a compares the force MAEs obtained using the
different models. MACE-MPC achieves an average force MAE of 57.7 meV~\AA$^{-1}$
across the five benchmark datasets, compared with 93.3 and 90.2 meV~\AA$^{-1}$
for MACE-MH-0 and MACE-MH-1, respectively. The remaining foundation models
exhibit substantially larger errors. The relative performance of MACE-MPC with
respect to the best-performing general-purpose foundation model for each
dataset is presented in Figure \ref{fig:mace_compare}b. MACE-MPC achieves the
lowest force MAE for four of the five benchmark systems, reducing the errors by
approximately 71\%, 69\%, 69\%, and 31\% for Au$_{25}$, Au$_{38}$, Cu$_{15}$,
and Au$_{13}$Cu$_4$, respectively. 

The Ag$_8$Pt$_4$ system represents the only exception, for which MACE-MH-1
achieves a lower force MAE (105.3 meV~\AA$^{-1}$) than MACE-MPC (147.6
meV~\AA$^{-1}$). This discrepancy may originate from the limited representation
of Ag--Pt coordination environments in the training dataset, highlighting the
need for additional reference configurations involving sparsely represented
heterometallic compositions.

To complement these five benchmark datasets, we also evaluated the performance
of all models on the 98 MPCs constituting the held-out test set. As shown in
Figure \ref{si:fig:testdata}, MACE-MPC consistently achieves lower force MAEs
than the competing foundation models.

The comparatively larger prediction errors of general-purpose MACE foundation models for MPCs may arise from the limited representation of nanocluster-specific chemical environments in their training datasets, as well as differences in the underlying levels of electronic structure theory. In contrast, MACE-MPC was specifically trained on PBE-D3 reference data, incorporating dispersion interactions relevant to MPCs. Collectively, these results highlight the advantages of developing domain-specific interatomic potentials for the chemically diverse coordination environments encountered in MPCs.

\subsection{Structural accuracy and long-timescale stability}

To investigate the ability of MACE-MPC to reproduce the structural dynamics of MPCs, we selected three representative systems: Au$_{25}$(p-MBA)$_{18}$, Ag$_{29}$(BDT)$_{12}$(TPP)$_4$, and Cu$_{36}$H$_{10}$(PET)$_{24}$(TPP)$_6$Cl$_2$ (where, BDT = benzenedithiolate, TPP = triphenylphosphine and PET = 2-phenylethanethiolate).

We first assessed the short-timescale structural accuracy of MACE-MPC through comparisons with AIMD trajectories. The probability distributions of metal--ligand bond lengths obtained from AIMD and MACE-MPC simulations  are presented in Figure~\ref{si:fig:aimd_hist}. The model reproduces the mean Au--S, Ag--P, Ag--S, Cu--P, and Cu--S bond lengths to within 0.04~\AA{} of the corresponding AIMD values. Although differences are observed in the widths of some distributions, the overall agreement supports the ability of MACE-MPC to reproduce the local coordination environments and short-timescale structural fluctuations of these MPCs.

\begin{figure}[!htbp]
    \centering
    \includegraphics[width=160mm]{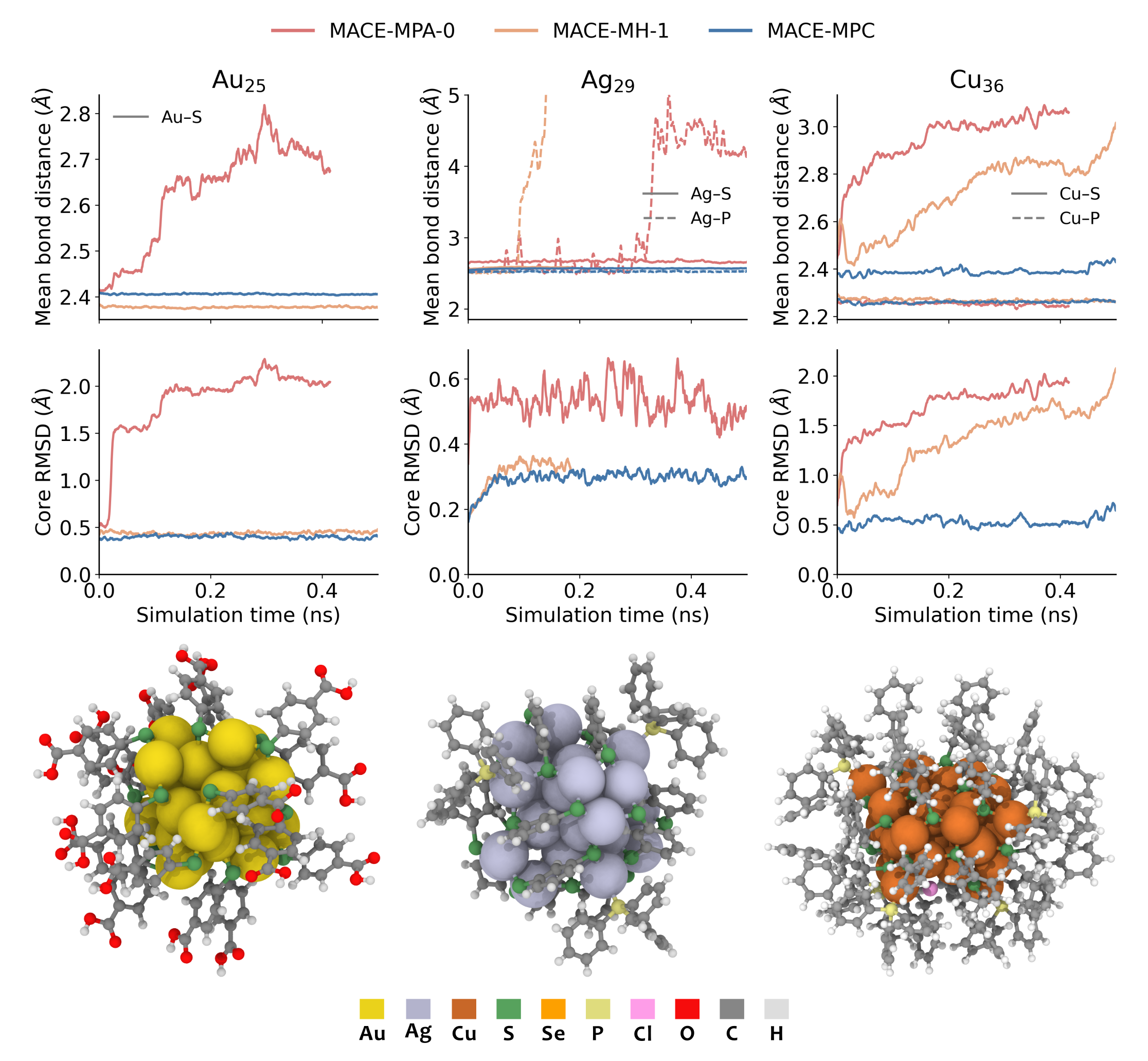}
    \caption{Structural stability of Au$_{25}$, Ag$_{29}$, and Cu$_{36}$ nanoclusters at 300 K using MACE-MPA-0, MACE-MH-1, and MACE-MPC. The upper and middle rows show the temporal evolution of mean metal--ligand distances and metallic framework RMSDs, respectively. Representative nanocluster structures are shown in the bottom row.}
    \label{fig:str_stability}
\end{figure}

We subsequently investigated the structural stability of the three MPCs through extended MLMD simulations at 300 K. Figure \ref{fig:str_stability} compares the temporal evolution of characteristic metal--ligand distances and metallic framework RMSDs obtained using MACE-MPC and general-purpose MACE foundation models.

For Au$_{25}$, MACE-MPA-0 exhibits a pronounced increase in the metallic framework RMSD, accompanied by an increase in the mean Au–S distance, whereas both MACE-MPC and MACE-MH-1 maintain relatively stable structural descriptors (Figure \ref{fig:str_stability}). For Ag$_{29}$, both general-purpose foundation models exhibit substantial increases in the mean Ag–P distance, suggesting disruption of the phosphine coordination environment. MACE-MPA-0 additionally exhibits larger metallic framework RMSDs (Figure \ref{fig:str_stability}). The stabilizing role of phosphine ligands in Ag$_{29}$ has been experimentally demonstrated by AbdulHalim et al., who reported enhanced nanocluster stability upon coordination of TPP ligands at the four tetrahedrally arranged surface sites.\cite{abdulhalim2015ag29} The preservation of Ag--P coordination throughout the 4.3~ns MACE-MPC trajectory is consistent with the reported stabilizing role of phosphine ligands (Figure \ref{si:fig:ag29_sim}).

The experimentally synthesized Cu$_{36}$ nanocluster has been reported to remain stable in chloroform for at least 24 hours.\cite{dong2021cu36h10} While the experimental and simulated environments differ, the preservation of the metallic framework and metal--ligand coordination environments throughout the 5.3~ns MACE-MPC simulation at 300~K is qualitatively consistent with the experimentally reported stability Figure \ref{si:fig:cu36_sim}. In contrast, substantial structural deviations are observed within 0.5~ns in simulations using MACE-MPA-0 and MACE-MH-1.

\subsection{Thermal stability}

\begin{figure}[!htbp]
    \centering
    \includegraphics[width=165mm]{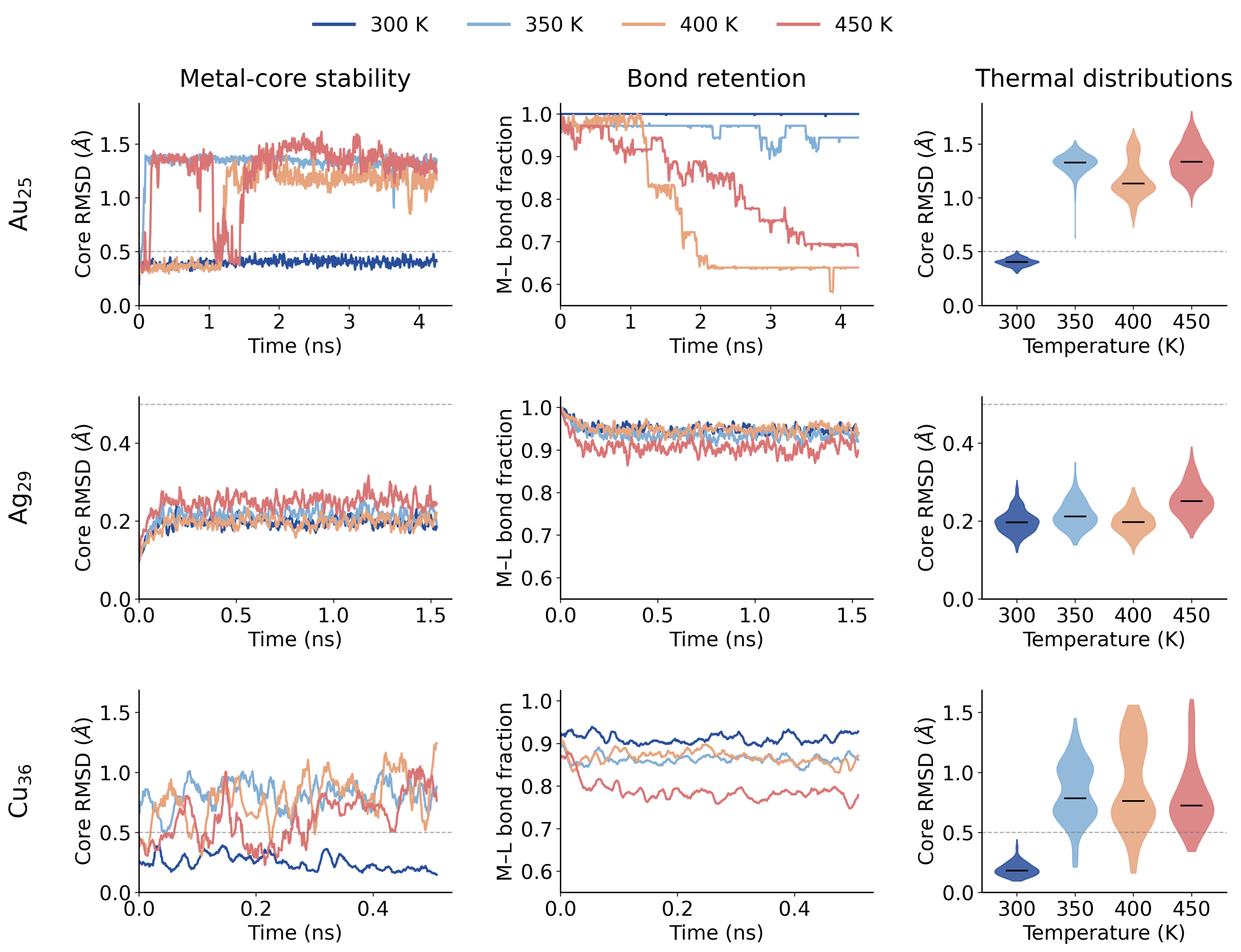}
    \caption{Thermal stability of Au$_{25}$ (Au$_{25}$(p-MBA)$_{18}$), Ag$_{29}$ (Ag$_{29}$(BDT)$_{12}$(TPP)$_4$), and Cu$_{36}$ (Cu$_{36}$H$_{10}$(PET)$_{24}$(TPP)$_6$Cl$_2$) at temperatures ranging from 300 to 450 K. The left and middle columns show the temporal evolution of the metal-core RMSD and the fraction of retained initial metal--ligand bonds, respectively. The right column presents the corresponding metal-core RMSD distributions obtained from the final 30\% of the unsmoothed trajectories, with horizontal markers indicating median values. The dashed horizontal lines indicate a reference metal-core RMSD of 0.5~\AA.}
    \label{fig:thermal_stability}
\end{figure}

The thermal stability of MPCs depends on their metallic composition, core structure, ligand chemistry, and steric environment.\cite{sudheeshkumar2020activation} To investigate the influence of temperature on nanocluster stability, we performed molecular dynamics simulations at temperatures ranging from 300 to 450 K. The temperature-dependent structural evolution was characterized using the metal-core RMSD and the fraction of retained initial metal–ligand bonds, as presented in Figure \ref{fig:thermal_stability}. The corresponding core RMSD distributions were obtained from the final 30\% of each trajectory.

The Au$_{25}$ nanocluster exhibits a pronounced temperature-dependent structural response. At 300 K, the core RMSD remains below approximately 0.5~\AA{}, with nearly complete retention of the initial Au--S bonds. At 350 K, the core RMSD increases to approximately 1.3~\AA{}, while more than 90\% of the initial Au--S bonds remain intact. This behavior suggests that substantial reconstruction of the metallic framework can occur without extensive disruption of the original metal--ligand coordination network. At 400 and 450 K, larger structural deviations are accompanied by a progressive reduction in the fraction of retained Au--S bonds, indicating more extensive rearrangements of the metallic framework and its ligand coordination environment.

In contrast, the Ag$_{29}$ nanocluster retains a comparatively stable metallic framework throughout the investigated temperature range. The core RMSD remains predominantly below 0.4~\AA{}, even at 450 K, while approximately 90\% or more of the initial metal--ligand bonds are retained. The relatively narrow RMSD distributions suggest that the metallic framework undergoes limited thermal deformation over the sampled trajectories. This relatively higher stability of Ag$_{29}$ may be partly associated with the stabilizing role of the additional phosphine ligands.
\cite{abdulhalim2015ag29} However, differences in ligand composition, experimental environment, and observation timescales preclude a direct quantitative comparison of thermal stability.

For Cu$_{36}$, the core RMSD remains relatively low at 300 K but increases substantially at elevated temperatures. The broader RMSD distributions at 350--450 K indicate enhanced structural fluctuations and deviations from the initial metallic framework. The reduction in metal--ligand bond retention becomes particularly pronounced at 450 K, suggesting increased rearrangement of the metal--ligand coordination network. Experimental investigations of the same Cu$_{36}$ nanocluster reported hydrogen release at approximately 383~K.\cite{dong2021cu36h10} The increased metallic framework fluctuations and rearrangement of metal--ligand coordination environments observed in our simulations are qualitatively consistent with the increasing structural susceptibility of Cu$_{36}$ at elevated temperatures. However, the structural descriptors considered here do not directly establish a hydrogen evolution mechanism.

Collectively, the temperature-dependent structural responses predicted by MACE-MPC are qualitatively consistent with previously reported experimental and computational observations for ligand-protected metal nanoclusters. In particular, the preservation of phosphine coordination in Ag$_{29}$, the temperature-induced structural rearrangements in Au$_{25}$, and the increased structural fluctuations in Cu$_{36}$ highlight the ability of MACE-MPC to capture chemically distinct nanocluster dynamics across a broad range of coordination environments.

\subsection{Free Energy of Dimerization}

Nanocluster association plays an important role in intercluster reactions and the formation of assemblies. Experimental investigations have identified stable dimer intermediates, highlighting the importance of intercluster metal--ligand interactions and ligand-shell organization.\cite{bose2024concise, acharya2025stable} To demonstrate the applicability of MACE-MPC beyond individual nanoclusters, we investigated the association of Au$_{25}$(PET)$_{18}$ (Au$_{25}$), Ag$_{14}$(PPh$_3$)$_8$(SPh)$_{12}$ (Ag$_{14}$), and Cu$_{14}$(P(3,4-Me$_2$Ph)$_3$)$_4$(SeCH$_2$Ph)$_{12}$ (Cu$_{14}$) MPCs using enhanced-sampling simulations. The dimerization free-energy profiles were reconstructed using the OPES-Explore,\cite{invernizzi2022exploration} with the distance between the centers of mass of the metallic frameworks of the two monomers as the collective variable.

\begin{figure}[!htbp]
    \centering
    \includegraphics[width=160mm]{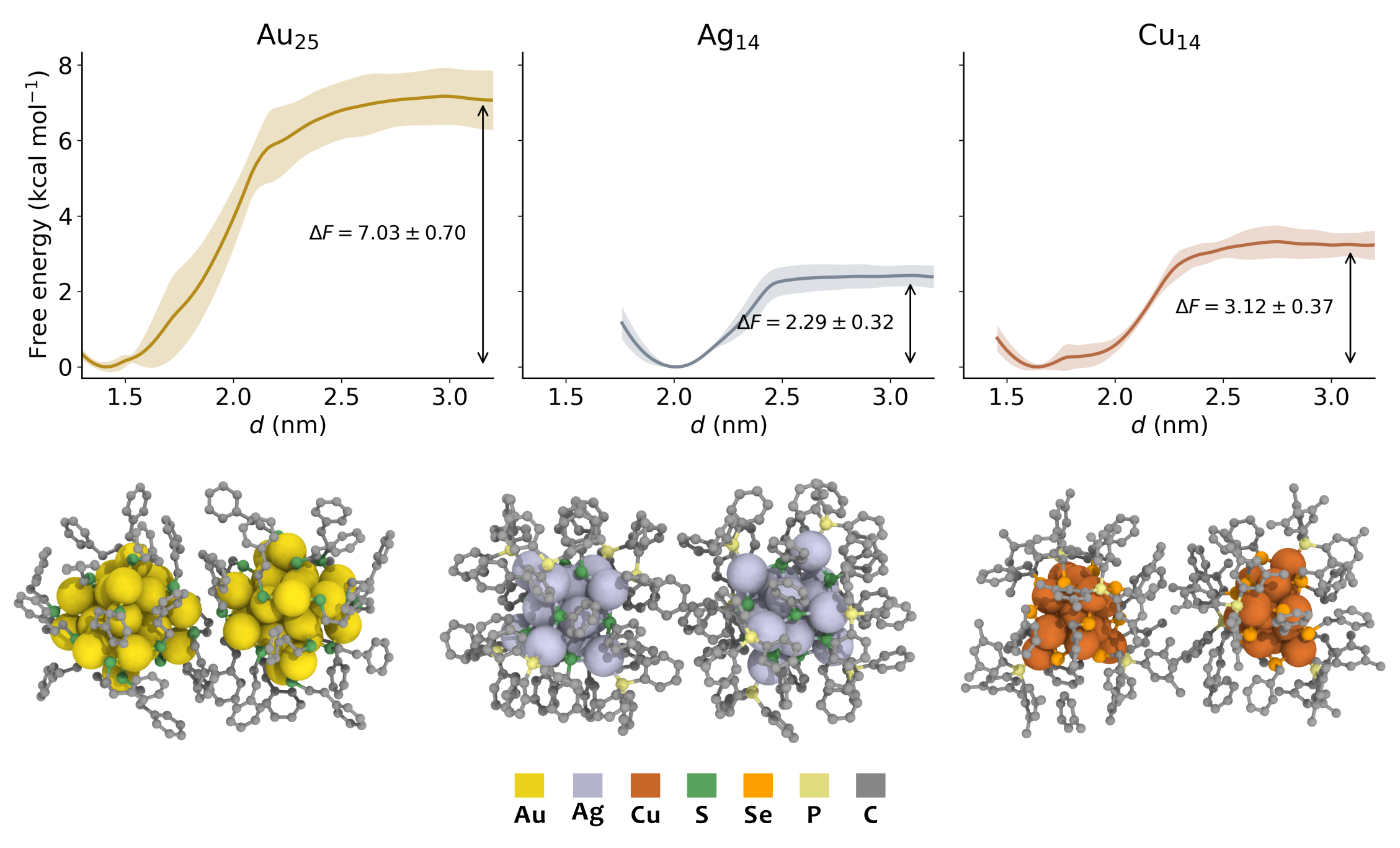}
    \caption{Dimerization free-energy profiles of Au$_{25}$, Ag$_{14}$, and Cu$_{14}$ nanoclusters obtained using MACE-MPC-driven enhanced-sampling simulations as a function of the distance ($d$) between the centers of mass of the metallic core. Shaded regions indicate one standard deviation, and arrows denote the free-energy differences between associated and separated states. Representative dimerized configurations are shown below each profile with hydrogen atoms omitted for clarity.}
    \label{fig:dimerization}
\end{figure}

As shown in Figure \ref{fig:dimerization}, the three nanocluster systems exhibit distinct free-energy profiles characterized by an associated minimum and a plateau at larger intercluster separations. The estimated free-energy differences between the associated minima and the separated-state plateaus are 7.03 ± 0.70, 2.29 ± 0.32, and 3.12 ± 0.37 kcal~mol$^{-1}$ for Au$_{25}$, Ag$_{14}$, and Cu$_{14}$, respectively. The differences in the association profiles may reflect variations in nanocluster size, ligand-shell organization, and intercluster interactions. These simulations illustrate the applicability of MACE-MPC to enhanced-sampling simulations beyond isolated clusters. 
However, because MACE-MPC uses a finite-range local representation and was trained predominantly on isolated MPCs, long-range intercluster dispersion and electrostatics are not explicitly described, and the computed $\Delta F$ values should therefore be interpreted with caution rather than as quantitatively accurate predictions of dimerization thermodynamics. The primary objective of these simulations is to demonstrate the potential of MACE-MPC as a starting point for investigating nanocluster association processes. For quantitative predictions, fine-tuning on DFT reference configurations of intercluster contacts, together with explicit long-range corrections, should be considered.

\section{Conclusion}
We have developed MACE-MPC, a transferable equivariant machine-learning interatomic potential for monolayer-protected metal nanoclusters, using a chemically diverse reference dataset comprising more than 1000 distinct MPC identities and 17,143 DFT-labeled configurations spanning 20 chemical elements. The model achieves composition-specific energy and force MAEs of 1.08–2.00 meV atom$^{-1}$ and 16.47–26.80 meV Å$^{-1}$, respectively, on previously unseen nanocluster identities within the represented chemical domain. Furthermore, MACE-MPC generally outperforms existing general-purpose MACE foundation models on the investigated benchmark datasets.

Geometry optimizations of 676 experimentally resolved MPCs demonstrate the ability of MACE-MPC to reproduce metallic frameworks and transfer interactions learned predominantly from ligand-truncated configurations to fully ligated nanoclusters. Comparisons with AIMD indicate its ability to reproduce local metal--ligand coordination environments, while nanosecond-scale simulations demonstrate its structural robustness. Temperature-dependent simulations further reveal distinct structural responses of Au-, Ag-, and Cu-based nanoclusters to thermal excitation. Enhanced-sampling simulations illustrate the potential of MACE-MPC for investigating nanocluster association processes.

Although the model remains limited by the chemical coverage of the reference dataset and the absence of explicit long-range, charge-dependent, and spin-dependent interactions, it provides a computationally efficient framework for investigating the structural dynamics of chemically diverse MPCs. The developed dataset and model establish a basis for future extensions toward reactive processes, self-assembly, and increasingly complex nanocluster environments.

\section{Methods}

\subsection{Density functional theory calculations}

Reference energies and atomic forces were calculated using the Quickstep module of the CP2K software package version 2026.1.\cite{kuhne2020cp2k} Exchange-correlation interactions were described using the Perdew-Burke-Ernzerhof (PBE) functional,\cite{perdew1996generalized} supplemented by Grimme's D3 dispersion correction\cite{grimme2010consistent} to account for van der Waals interactions. The Gaussian and plane waves (GPW) approach was employed together with Goedecker-Teter-Hutter (GTH) pseudopotentials\cite{goedecker1996separable} and DZVP-MOLOPT-SR Gaussian basis sets.\cite{vandevondele2007gaussian} The plane-wave density cutoff was set to 450 Ry, with a relative cutoff of 60 Ry and four multigrid levels.

Electronic self-consistency was achieved using a Self Consistent Field (SCF) convergence criterion of $10^{-6}$. Orbital occupations were treated using Fermi--Dirac smearing at an electronic temperature of 300 K. Broyden mixing with a mixing parameter of 0.4 was employed to facilitate electronic convergence, and 200 additional molecular orbitals were included. The DFT calculations were performed using simulation cells sufficiently large to accommodate the nanoclusters, with the cell dimensions were selected according to the size of each nanocluster.

The charge and spin states of the nanoclusters were assigned based on their experimentally reported electronic states wherever available. The majority of the MPCs in the dataset were treated as neutral systems with a singlet spin state. However, since most experimentally resolved Au$_{25}$ MPCs exhibit an anionic charge state, the reference DFT calculations for these nanoclusters were performed with a net charge of $-1$. For other MPCs with experimentally reported anionic ($-1$) or cationic ($+1$) charge states, the corresponding net charges were explicitly considered in the DFT calculations. Similarly, spin-polarized calculations with a doublet spin state were performed for MPCs with experimentally reported doublet ground states. This approach was adopted to ensure that the reference energies and forces correspond to the experimentally relevant electronic states of the respective nanoclusters.

Although the reference dataset incorporates different charge and spin states, these quantities are not explicitly encoded in the present MACE-MPC model. Consequently, the model is intended to describe MPCs in their respective reference electronic states rather than distinguish between different charge or spin states of the same nanocluster.

\subsection{Machine-learning interatomic potential}

MACE-MPC was developed using the equivariant message-passing architecture of the MACE framework version 0.3.14.\cite{batatia2022mace} The potential represents the total energy of a nanocluster as a sum of learned atomic energy contributions,

\begin{equation}
E_{\mathrm{MACE}} = \sum_{i=1}^{N} E_i \left(\mathcal{N}_i;\boldsymbol{\theta}\right),
\end{equation}

where $N$ is the number of atoms, $\mathcal{N}_i$ denotes the local atomic environment of atom $i$ within a finite interaction cutoff, and $\boldsymbol{\theta}$ represents the trainable model parameters. Atomic environments are encoded using equivariant representations that incorporate chemical identities and spatial relationships while preserving the required rotational and permutation symmetries. Atomic forces are obtained as the negative gradients of the predicted total energy with respect to atomic positions,

\begin{equation}
\mathbf{F}_i = -\frac{\partial E_{\mathrm{MACE}}}{\partial \mathbf{r}_i}.
\end{equation}

The MACE-MPC architecture comprised two message-passing interaction layers with 64 feature channels and a radial interaction cutoff of 6.0 \AA. The maximum angular momentum was set to l$_{\mathrm{max}}=1$, and the correlation order was set to 3, enabling the representation of higher-order atomic correlations within the local environment. The model was trained using DFT reference energies and atomic forces obtained from chemically diverse metal nanoclusters. Element-specific reference atomic energies were supplied for the chemical species represented in the training dataset.

Model optimization employed a two-stage training strategy combining energy and force losses. During the initial 150 epochs, the energy and force loss weights were set to 10 and 100, respectively, emphasizing the accurate description of atomic forces. From epoch 150 onward, stochastic weight averaging (SWA) was employed, with the energy loss weight increased to 1000 while maintaining the force loss weight at 100. The learning rate during the second training stage was set to $10^{-3}$ to facilitate the refinement of energy predictions while preserving force accuracy. An exponential moving average of the model parameters with a decay factor of 0.99 was maintained throughout training.

\subsection{Geometry optimization and structural comparison}

To assess the structural transferability of MACE-MPC, fully ligated MPCs obtained from experimental single-crystal X-ray diffraction structures were subjected to geometry optimization after removing solvent molecules and counterions. The MACE-MPC potential was interfaced with the Atomic Simulation Environment (ASE),\cite{hjorth2017atomic} and geometry optimizations were performed using the limited-memory Broyden–Fletcher–Goldfarb–Shanno (LBFGS) algorithm with a maximum atomic force convergence criterion of 0.01 eV Å$^{-1}$ and a maximum of 2,500 optimization steps.

The structural deviations between the optimized and experimental geometries were quantified using the RMSD,

\begin{equation}
\mathrm{RMSD} = \sqrt{\frac{1}{N}\sum_{i=1}^{N} \left\|\mathbf{r}_i^{\mathrm{opt}} - \mathbf{r}_i^{\mathrm{ref}}\right\|^2}.
\end{equation}

where $N$ is the number of atoms included in the comparison, and $\mathbf{r}_{i}^{\mathrm{opt}}$ and $\mathbf{r}_{i}^{\mathrm{ref}}$ denote the corresponding atomic positions after removal of rigid-body translations and rotations. Two RMSD descriptors were evaluated, considering either the metal atoms or all non-hydrogen atoms.

\subsection{Structural stability analysis}

The structural evolution of the nanoclusters during molecular dynamics simulations was characterized using RMSDs, metal--ligand bond distances, and the fraction of retained initial metal--ligand bonds.

The RMSDs were calculated relative to the initial nanocluster structures after removing rigid-body translations and rotations.

The fraction of retained initial metal--ligand bonds was calculated as

\begin{equation}
    Q_{\mathrm{ML}}(t) = \frac{|\mathcal{B}(t)\cap\mathcal{B}(0)|} {|\mathcal{B}(0)|},
\end{equation}

where $\mathcal{B}(0)$ and $\mathcal{B}(t)$ denote the sets of metal--ligand contacts in the initial configuration and at simulation time $t$, respectively.

For visualization, the time-dependent structural descriptors were smoothed using a centered moving average with a 10 ps window. The temperature-dependent RMSD distributions were obtained from the final 30\% of the unsmoothed trajectory data at each temperature.

\subsection{Evaluation of model accuracy}

The predictive accuracy of the machine-learning potentials was evaluated using the mean absolute errors of energies and Cartesian force components relative to the DFT reference data. The energy MAE per atom was calculated as

\begin{equation}
    \mathrm{MAE}_{E} = \frac{1}{N_{\mathrm{conf}}}   \sum_{k=1}^{N_{\mathrm{conf}}} \frac{|E_k^{\mathrm{ML}}-E_k^{\mathrm{DFT}}|
    }{N_k},
\end{equation}

where $N_{\mathrm{conf}}$ is the number of configurations and $N_k$ is the number of atoms in configuration $k$.

The force MAE was calculated as

\begin{equation}
    \mathrm{MAE}_{F} = \frac{ \displaystyle \sum_{k=1}^{N_{\mathrm{conf}}}
    \sum_{i=1}^{N_k} \sum_{\alpha=x,y,z} \left| F_{ki\alpha}^{\mathrm{ML}}-
    F_{ki\alpha}^{\mathrm{DFT}} \right| }{3\displaystyle\sum_{k=1}^{N_{\mathrm{conf}}}N_k}.
\end{equation}

Here, $F_{ki\alpha}^{\mathrm{ML}}$ and $F_{ki\alpha}^{\mathrm{DFT}}$ denote the predicted and reference force components, respectively, for atom $i$ in configuration $k$ along Cartesian direction $\alpha$.

For comparisons against general-purpose foundation models, the relative force error for each nanocluster dataset was defined as

\begin{equation}
R = \frac{\mathrm{MAE}_{F}^{\mathrm{MACE-MPC}}}
{\min_j\left(\mathrm{MAE}_{F}^{j}\right)}.
\end{equation}

where $j$ denotes the competing foundation models. Values of $R<1$ indicate a lower force MAE for MACE-MPC.

\subsection{Molecular dynamics simulations}

To iteratively generate configurations for model training, MD simulations were performed using the Atomic Simulation Environment (ASE), interfaced with MACE through the \texttt{MACECalculator}. Starting from representative nanocluster configurations, trajectories were propagated using the current machine-learning potential to sample thermally accessible structural fluctuations. The ASE simulations were performed in the canonical (NVT) ensemble using a Nos\'e--Hoover chain thermostat.\cite{martyna1992nose} A timestep of 0.5 fs was employed, with a thermostat damping time of 10 fs. Atomic velocities were initialized according to the Maxwell--Boltzmann distribution.

Final production MD simulations were performed using the Large-scale Atomic/Molecular Massively Parallel Simulator (LAMMPS),\cite{thompson2022lammps} with the trained MACE-MPC potential interfaced through the Kokkos-accelerated MACE implementation. The equations of motion were integrated using the velocity-Verlet algorithm with a timestep of 0.5 fs. A Nos\'e--Hoover thermostat\cite{evans1985nose} was employed to maintain the target temperature. Atomic velocities were initialized from a Gaussian distribution corresponding to the target temperature. Total linear momentum was periodically removed to suppress translational drift. Nonperiodic boundary conditions were applied along all three Cartesian directions for simulations of isolated nanoclusters.

\subsection{Locality-sensitive hashing-based configuration selection}

To reduce the computational cost of DFT reference calculations while retaining structural diversity, we employed a configuration selection strategy based on locality-sensitive hashing (LSH).\cite{anmol2025locality} Each atomic configuration was represented using Smooth Overlap of Atomic Positions (SOAP) descriptors\cite{bartok2013representing}, yielding a descriptor matrix $\mathbf{S}\in\mathbb{R}^{N\times d}$, where $N$ is the number of atoms and $d$ is the SOAP descriptor dimension. The matrix was flattened into a configuration vector $\mathbf{c}\in\mathbb{R}^{Nd}$, and the descriptors from all $N_c$ configurations were assembled into a matrix $\mathbf{C}\in\mathbb{R}^{N_c\times Nd}$.

To reduce the dimensionality of the descriptors, principal component analysis (PCA) was applied, yielding a reduced representation $\mathbf{C}'\in\mathbb{R}^{N_c\times D}$, where $D\ll Nd$. Structural similarity was subsequently assessed using LSH based on random projections. A projection matrix $\mathbf{W}\in\mathbb{R}^{N_H\times D}$ was generated by sampling its elements from a standard normal distribution, $\mathcal{N}(0,1)$, where $N_H$ denotes the number of hash functions. The reduced descriptors were projected into the hash space according to

\begin{equation}
    \mathbf{H}=\mathbf{C}'\mathbf{W}^{\mathrm{T}},
\end{equation}

where $\mathbf{H}\in\mathbb{R}^{N_c\times N_H}$ contains the projected descriptors. Each projection was subsequently discretized using

\begin{equation}
    H_k(h_{ij})=
    \left\lfloor\frac{h_{ij}+b}{\sigma}\right\rfloor,
\end{equation}

where $h_{ij}$ is the projection of configuration $i$ onto the $j$-th random vector, $\sigma$ controls the hash-bin width, and $b$ is a random offset sampled from $\mathcal{U}(-\sigma,\sigma)$. Configurations were grouped into hash buckets according to the maximum hash value obtained across the $N_H$ projections, and one configuration was randomly selected from each bucket. This procedure reduced redundancy among structurally similar configurations while retaining a diverse subset for subsequent DFT calculations and iterative model training.

\subsection{Enhanced sampling and free-energy calculations}

The developed MACE-MPC potential was further applied to investigate the free-energy landscapes associated with nanocluster dimerization. To do so, we employed the On-the-fly Probability Enhanced Sampling (OPES) method,\cite{invernizzi2020rethinking, invernizzi2022exploration} a collective variable (CV)-based approach implemented in the open-source PLUMED plugin.\cite{plumed2019promoting, tribello2014plumed} The free-energy profiles were evaluated along a simple collective variable that is the distance between the center of mass (COM) of the metal core of two monomers. The resulting free-energy surface was used to characterize the relative stability of the associated and dissociated states.

\section{Data availability}

The DFT reference datasets, training, validation, and test configurations, trained MACE-MPC model, and computational scripts used in this work will be made publicly available in an open-access repository upon publication.

\begin{acknowledgement}

We acknowledge the Anusandhan National Research Foundation (ANRF) for financial support under grant number ANRF/ARG/2025/005949/CS. We also thank IIT Delhi HPC facility (FIST) for computational resources.

\end{acknowledgement}

\section*{Supporting Information}

Additional details of dataset construction and chemical diversity, benchmark datasets, comparisons with general-purpose MACE foundation models, structural transferability analyses, AIMD comparisons, and long-timescale molecular dynamics simulations of individual nanoclusters.

\bibliography{ref}

@article{chakraborty2017atomically,
  title={Atomically precise clusters of noble metals: emerging link between atoms and nanoparticles},
  author={Chakraborty, Indranath and Pradeep, Thalappil},
  journal={Chem. Rev.},
  volume={117},
  number={12},
  pages={8208--8271},
  year={2017},
  publisher={ACS Publications}
}

@article{jin2016atomically,
  title={Atomically precise colloidal metal nanoclusters and nanoparticles: fundamentals and opportunities},
  author={Jin, Rongchao and Zeng, Chenjie and Zhou, Meng and Chen, Yuxiang},
  journal={Chem. Rev.},
  volume={116},
  number={18},
  pages={10346--10413},
  year={2016},
  publisher={ACS Publications}
}

@article{tang2018insights,
  title={Insights into interfaces, stability, electronic properties, and catalytic activities of atomically precise metal nanoclusters from first principles},
  author={Tang, Qing and Hu, Guoxiang and Fung, Victor and Jiang, De-en},
  journal={Acc. Chem. Res.},
  volume={51},
  number={11},
  pages={2793--2802},
  year={2018},
  publisher={ACS Publications}
}

@article{malola2021prospects,
  title={Prospects and challenges for computer simulations of monolayer-protected metal clusters},
  author={Malola, Sami and H{\"a}kkinen, Hannu},
  journal={Nat. Commun.},
  volume={12},
  number={1},
  pages={2197},
  year={2021},
  publisher={Nature Publishing Group UK London}
}

@article{liu2024mechanism,
  title={Mechanism Insight into Metal Exchange between Au25 (SR) 18--/Ag25 (SR) 18--Clusters and Metal Ions from Ab Initio Molecular Dynamics Simulations},
  author={Liu, Hengzhi and Wang, Pu and Pei, Yong},
  journal={Inorganic Chemistry},
  volume={63},
  number={19},
  pages={8625--8635},
  year={2024},
  publisher={ACS Publications}
}

@article{tiwari2025modeling,
  title={Modeling catalytic reaction on ligand-protected metal nanoclusters},
  author={Tiwari, Vikas and Karmakar, Tarak},
  journal={Chemical Science},
  volume={16},
  number={26},
  pages={12080--12086},
  year={2025},
  publisher={The Royal Society of Chemistry}
}

@article{matus2023understanding,
  title={Understanding ligand-protected noble metal nanoclusters at work},
  author={Matus, Mar{\'\i}a Francisca and H{\"a}kkinen, Hannu},
  journal={Nat. Rev. Mater.},
  volume={8},
  number={6},
  pages={372--389},
  year={2023},
  publisher={Nature Publishing Group UK London}
}

@article{qian2024molecular,
  title={Molecular interactions in atomically precise metal nanoclusters},
  author={Qian, Jing and Yang, Zhucheng and Lyu, Jingkuan and Yao, Qiaofeng and Xie, Jianping},
  journal={Precision Chemistry},
  volume={2},
  number={10},
  pages={495--517},
  year={2024},
  publisher={ACS Publications}
}

@article{pohjolainen2016unified,
  title={A unified AMBER-compatible molecular mechanics force field for thiolate-protected gold nanoclusters},
  author={Pohjolainen, Emmi and Chen, Xi and Malola, Sami and Groenhof, Gerrit and H{\"a}kkinen, Hannu},
  journal={J. Chem. Theory Comput.},
  volume={12},
  number={3},
  pages={1342--1350},
  year={2016},
  publisher={ACS Publications}
}

@article{tiwari2023understanding,
  title={Understanding molecular aggregation of ligand-protected atomically-precise metal nanoclusters},
  author={Tiwari, Vikas and Karmakar, Tarak},
  journal={The Journal of Physical Chemistry Letters},
  volume={14},
  number={29},
  pages={6686--6694},
  year={2023},
  publisher={American Chemical Society}
}

@article{bhattacharyya2024electrostatic,
  title={Electrostatic-driven self-assembly of Janus-like monolayer-protected metal nanoclusters},
  author={Bhattacharyya, Anushna and Tiwari, Vikas and Karmakar, Tarak},
  journal={The journal of physical chemistry letters},
  volume={15},
  number={3},
  pages={687--692},
  year={2024},
  publisher={American Chemical Society}
}

@article{tiwari2024molecular,
  title={A molecular dynamics study on the ion-mediated self-assembly of monolayer-protected nanoclusters},
  author={Tiwari, Vikas and Bhattacharyya, Anushna and Karmakar, Tarak},
  journal={Nanoscale},
  volume={16},
  number={32},
  pages={15141--15147},
  year={2024},
  publisher={The Royal Society of Chemistry}
}

@article{yadav2025multiscale,
  title={Multiscale Modeling Approach to Chiral Nanocluster Self-Assembly},
  author={Yadav, Neha and Tiwari, Vikas and Mondal, Soumya and Karmakar, Tarak},
  journal={The Journal of Physical Chemistry Letters},
  volume={16},
  number={39},
  pages={10187--10194},
  year={2025},
  publisher={American Chemical Society}
}

@article{mondal2025insights,
  title={Insights into the Interactions Between Monolayer-Protected Metal Nanoclusters and Amyloid-$\beta$ Fibrils},
  author={Mondal, Soumya and Karmakar, Tarak},
  journal={Advanced Theory and Simulations},
  volume={8},
  number={10},
  pages={e00613},
  year={2025},
  publisher={Wiley Online Library}
}

@article{mondal2025unveiling,
  title={Unveiling Interactions of a Peptide-Bound Monolayer-Protected Metal Nanocluster with a Lipid Bilayer},
  author={Mondal, Soumya and Karmakar, Tarak},
  journal={The Journal of Physical Chemistry Letters},
  volume={16},
  number={13},
  pages={3351--3358},
  year={2025},
  publisher={ACS Publications}
}

@article{tiwari2023insights,
  title={Insights into the interactions of peptides with monolayer-protected metal nanoclusters},
  author={Tiwari, Vikas and Garg, Sonali and Karmakar, Tarak},
  journal={ACS Appl. Bio Mater.},
  volume={7},
  number={2},
  pages={685--691},
  year={2023},
  publisher={ACS Publications}
}

@article{behler2007generalized,
  title={Generalized neural-network representation of high-dimensional potential-energy surfaces},
  author={Behler, J{\"o}rg and Parrinello, Michele},
  journal={Phys. Rev. Lett.},
  volume={98},
  number={14},
  pages={146401},
  year={2007},
  publisher={APS}
}

@article{zeng2023deepmd,
  title={DeePMD-kit v2: A software package for deep potential models},
  author={Zeng, Jinzhe and Zhang, Duo and Lu, Denghui and Mo, Pinghui and Li, Zeyu and Chen, Yixiao and Rynik, Mari{\'a}n and Huang, Li’ang and Li, Ziyao and Shi, Shaochen and others},
  journal={J. Chem. Phys.},
  volume={159},
  number={5},
  pages={054801},
  year={2023},
  publisher={AIP Publishing}
}

@article{zhang2018deep,
  title={Deep potential molecular dynamics: a scalable model with the accuracy of quantum mechanics},
  author={Zhang, Linfeng and Han, Jiequn and Wang, Han and Car, Roberto and E, Weinan},
  journal={Phys. Rev. Lett.},
  volume={120},
  number={14},
  pages={143001},
  year={2018},
  publisher={APS}
}

@article{zeng2025deepmd,
  title={DeePMD-kit v3: a multiple-backend framework for machine learning potentials},
  author={Zeng, Jinzhe and Zhang, Duo and Peng, Anyang and Zhang, Xiangyu and He, Sensen and Wang, Yan and Liu, Xinzijian and Bi, Hangrui and Li, Yifan and Cai, Chun and others},
  journal={Journal of chemical theory and computation},
  volume={21},
  number={9},
  pages={4375--4385},
  year={2025},
  publisher={ACS Publications}
}

@article{jager2018machine,
  title={Machine learning hydrogen adsorption on nanoclusters through structural descriptors},
  author={J{\"a}ger, Marc OJ and Morooka, Eiaki V and Federici Canova, Filippo and Himanen, Lauri and Foster, Adam S},
  journal={npj Comput. Mater.},
  volume={4},
  number={1},
  pages={37},
  year={2018},
  publisher={Nature Publishing Group UK London}
}

@article{panapitiya2018machine,
  title={Machine-learning prediction of CO adsorption in thiolated, Ag-alloyed Au nanoclusters},
  author={Panapitiya, Gihan and Avenda{\~n}o-Franco, Guillermo and Ren, Pengju and Wen, Xiaodong and Li, Yongwang and Lewis, James P},
  journal={J. Am. Chem. Soc.},
  volume={140},
  number={50},
  pages={17508--17514},
  year={2018},
  publisher={ACS Publications}
}

@article{mastracco2022chemistry,
  title={Chemistry-informed machine learning enables discovery of DNA-stabilized silver nanoclusters with near-infrared fluorescence},
  author={Mastracco, Peter and Gonz{\`a}lez-Rosell, Anna and Evans, Joshua and Bogdanov, Petko and Copp, Stacy M},
  journal={ACS Nano},
  volume={16},
  number={10},
  pages={16322--16331},
  year={2022},
  publisher={ACS Publications}
}

@article{jager2020efficient,
  title={Efficient machine-learning-aided screening of hydrogen adsorption on bimetallic nanoclusters},
  author={Jager, Marc OJ and Ranawat, Yashasvi S and Canova, Filippo Federici and Morooka, Eiaki V and Foster, Adam S},
  journal={ACS Comb. Sci.},
  volume={22},
  number={12},
  pages={768--781},
  year={2020},
  publisher={ACS Publications}
}

@article{tang2024discovering,
  title={Discovering Syntheses of Atomically Precise Metal Nanoclusters by Applying Machine Learning to a High-Throughput Platform},
  author={Tang, Li and Wang, Li and Wang, Bin and Pei, Yong and Wang, Shuxin},
  journal={Chem. Eur. J.},
  pages={e202302602},
  year={2024},
  publisher={Wiley Online Library}
}

@article{ghosh2022understanding,
  title={Understanding the trend in core--shell preferences for bimetallic nanoclusters: A machine learning approach},
  author={Ghosh, Aishwaryo and Datta, Soumendu and Saha-Dasgupta, Tanusri},
  journal={J. Phys. Chem. C},
  volume={126},
  number={15},
  pages={6847--6853},
  year={2022},
  publisher={ACS Publications}
}

@article{zeni2018building,
  title={Building machine learning force fields for nanoclusters},
  author={Zeni, Claudio and Rossi, Kevin and Glielmo, Aldo and Fekete, {\'A}d{\'a}m and Gaston, Nicola and Baletto, Francesca and De Vita, Alessandro},
  journal={J. Chem. Phys.},
  volume={148},
  number={24},
  pages={241739},
  year={2018},
  publisher={AIP Publishing}
}

@article{mastracco2023beyond,
  title={Beyond nature's base pairs: machine learning-enabled design of DNA-stabilized silver nanoclusters},
  author={Mastracco, Peter and Copp, Stacy M},
  journal={Chem. Commun.},
  volume={59},
  number={69},
  pages={10360--10375},
  year={2023},
  publisher={Royal Society of Chemistry}
}

@article{bharadwaj2025machine,
  title={Machine Learning-Driven Screening of Atomically Precise Pure Metal Nanoclusters for Oxygen Reduction},
  author={Bharadwaj, Nishchal and Roy, Diptendu and Das, Amitabha and Pathak, Biswarup},
  journal={ACS Mater. Lett.},
  volume={7},
  pages={500--507},
  year={2025},
  publisher={ACS Publications}
}

@article{pihlajamaki2020monte,
  title={Monte Carlo simulations of Au38 (SCH3) 24 nanocluster using distance-based machine learning methods},
  author={Pihlajamaki, Antti and Hamalainen, Joonas and Linja, Joakim and Nieminen, Paavo and Malola, Sami and Karkkainen, Tommi and H{\"a}kkinen, Hannu},
  journal={J. Phys. Chem. A},
  volume={124},
  number={23},
  pages={4827--4836},
  year={2020},
  publisher={ACS Publications}
}

@article{wang2021deep,
  title={Deep learning accelerated determination of hydride locations in metal nanoclusters},
  author={Wang, Song and Wu, Zili and Dai, Sheng and Jiang, De-en},
  journal={Angew. Chem.},
  volume={133},
  number={22},
  pages={12397--12400},
  year={2021},
  publisher={Wiley Online Library}
}

@article{mccandler2024gold,
  title={Gold--Thiolate Nanocluster Dynamics and Intercluster Reactions Enabled by a Machine Learned Interatomic Potential},
  author={McCandler, Caitlin A and Pihlajam{\"a}ki, Antti and Malola, Sami and H{\"a}kkinen, Hannu and Persson, Kristin A},
  journal={ACS Nano},
  volume={18},
  number={29},
  pages={19014--19023},
  year={2024},
  publisher={ACS Publications}
}

@article{banik2024development,
  title={Development of a Machine Learning Potential to Study the Structure and Thermodynamics of Nickel Nanoclusters},
  author={Banik, Suvo and Dutta, Partha Sarathi and Manna, Sukriti and Sankaranarayanan, Subramanian KRS},
  journal={J. Phys. Chem. A},
  volume={128},
  number={47},
  pages={10259--10271},
  year={2024},
  publisher={ACS Publications}
}

@article{tiwari2025atomistic,
  title={Atomistic details of nanocluster formation from machine-learned-potential-based simulations},
  author={Tiwari, Vikas and Karmakar, Tarak},
  journal={Nano Letters},
  volume={25},
  number={14},
  pages={5940--5946},
  year={2025},
  publisher={American Chemical Society}
}

@article{sabooni2025thermal,
  title={Thermal dynamics and coalescence of Au144 (SR) 60 clusters from a machine-learned potential},
  author={Sabooni Asre Hazer, Maryam and Malola, Sami and H{\"a}kkinen, Hannu},
  journal={Nature Communications},
  volume={17},
  number={1},
  pages={971},
  year={2025},
  publisher={Nature Publishing Group UK London}
}

@article{sabooni2026machine,
  title={Machine Learning--Driven Insights Into the Self-Assembly of Gold--Thiolate Nanoclusters},
  author={Sabooni Asre Hazer, Maryam and H{\"a}kkinen, Hannu},
  journal={Aggregate},
  volume={7},
  number={5},
  pages={e70364},
  year={2026},
  publisher={Wiley Online Library}
}

@article{sudheeshkumar2020activation,
  title={Activation of atom-precise clusters for catalysis},
  author={Sudheeshkumar, V and Sulaiman, Kazeem O and Scott, Robert WJ},
  journal={Nanoscale Advances},
  volume={2},
  number={1},
  pages={55--69},
  year={2020},
  publisher={The Royal Society of Chemistry}
}

@article{batatia2022mace,
  title={MACE: Higher order equivariant message passing neural networks for fast and accurate force fields},
  author={Batatia, Ilyes and Kovacs, David P and Simm, Gregor and Ortner, Christoph and Cs{\'a}nyi, G{\'a}bor},
  journal={Advances in neural information processing systems},
  volume={35},
  pages={11423--11436},
  year={2022}
}

@article{musaelian2023learning,
  title={Learning local equivariant representations for large-scale atomistic dynamics},
  author={Musaelian, Albert and Batzner, Simon and Johansson, Anders and Sun, Lixin and Owen, Cameron J and Kornbluth, Mordechai and Kozinsky, Boris},
  journal={Nature Communications},
  volume={14},
  number={1},
  pages={579},
  year={2023},
  publisher={Nature Publishing Group UK, London}
}

@article{batzner20223,
  title={E (3)-equivariant graph neural networks for data-efficient and accurate interatomic potentials},
  author={Batzner, Simon and Musaelian, Albert and Sun, Lixin and Geiger, Mario and Mailoa, Jonathan P and Kornbluth, Mordechai and Molinari, Nicola and Smidt, Tess E and Kozinsky, Boris},
  journal={Nature communications},
  volume={13},
  number={1},
  pages={2453},
  year={2022},
  publisher={Nature Publishing Group UK, London}
}

@article{deng2023chgnet,
  title={CHGNet as a pretrained universal neural network potential for charge-informed atomistic modelling},
  author={Deng, Bowen and Zhong, Peichen and Jun, KyuJung and Riebesell, Janosh and Han, Kevin and Bartel, Christopher J and Ceder, Gerbrand},
  journal={Nature Machine Intelligence},
  volume={5},
  number={9},
  pages={1031--1041},
  year={2023},
  publisher={Nature Publishing Group UK London}
}

@article{yang2024mattersim,
  title={Mattersim: A deep learning atomistic model across elements, temperatures and pressures},
  author={Yang, Han and Hu, Chenxi and Zhou, Yichi and Liu, Xixian and Shi, Yu and Li, Jielan and Li, Guanzhi and Chen, Zekun and Chen, Shuizhou and Zeni, Claudio and others},
  journal={arXiv preprint arXiv:2405.04967},
  year={2024}
}

@article{park2024scalable,
  title={Scalable parallel algorithm for graph neural network interatomic potentials in molecular dynamics simulations},
  author={Park, Yutack and Kim, Jaesun and Hwang, Seungwoo and Han, Seungwu},
  journal={Journal of chemical theory and computation},
  volume={20},
  number={11},
  pages={4857--4868},
  year={2024},
  publisher={ACS Publications}
}

@misc{groom2016cambridge,
  title={The Cambridge structural database Acta Crystallogr B, 72: 171--179},
  author={Groom, CR and Bruno, IJ and Lightfoot, MP and Ward, SC},
  year={2016}
}

@article{anmol2025locality,
  title={Locality-sensitive hashing-based data set reduction for deep potential training},
  author={Anmol and Sirohi, Anuj Kumar and Neha and Jayadeva and Kumar, Sandeep and Karmakar, Tarak},
  journal={Journal of Chemical Theory and Computation},
  volume={21},
  number={12},
  pages={6113--6120},
  year={2025},
  publisher={ACS Publications}
}

@article{bartok2013representing,
  title={On representing chemical environments},
  author={Bart{\'o}k, Albert P and Kondor, Risi and Cs{\'a}nyi, G{\'a}bor},
  journal={Physical Review B—Condensed Matter and Materials Physics},
  volume={87},
  number={18},
  pages={184115},
  year={2013},
  publisher={APS}
}

@article{kuhne2020cp2k,
  title={CP2K: An electronic structure and molecular dynamics software package-Quickstep: Efficient and accurate electronic structure calculations},
  author={K{\"u}hne, Thomas D and Iannuzzi, Marcella and Del Ben, Mauro and Rybkin, Vladimir V and Seewald, Patrick and Stein, Frederick and Laino, Teodoro and Khaliullin, Rustam Z and Sch{\"u}tt, Ole and Schiffmann, Florian and others},
  journal={The Journal of Chemical Physics},
  volume={152},
  number={19},
  pages={194103},
  year={2020},
  publisher={AIP Publishing}
}

@article{invernizzi2020rethinking,
  title={Rethinking metadynamics: from bias potentials to probability distributions},
  author={Invernizzi, Michele and Parrinello, Michele},
  journal={The journal of physical chemistry letters},
  volume={11},
  number={7},
  pages={2731--2736},
  year={2020},
  publisher={ACS Publications}
}

@article{invernizzi2022exploration,
  title={Exploration vs convergence speed in adaptive-bias enhanced sampling},
  author={Invernizzi, Michele and Parrinello, Michele},
  journal={Journal of Chemical Theory and Computation},
  volume={18},
  number={6},
  pages={3988--3996},
  year={2022},
  publisher={ACS Publications}
}

@article{tribello2014plumed,
  title={PLUMED 2: New feathers for an old bird},
  author={Tribello, Gareth A and Bonomi, Massimiliano and Branduardi, Davide and Camilloni, Carlo and Bussi, Giovanni},
  journal={Computer physics communications},
  volume={185},
  number={2},
  pages={604--613},
  year={2014},
  publisher={Elsevier}
}

@article{plumed2019promoting,
  title={Promoting transparency and reproducibility in enhanced molecular simulations},
  journal={Nature methods},
  volume={16},
  number={8},
  pages={670--673},
  year={2019},
  publisher={Nature Publishing Group US New York}
}

@article{perdew1996generalized,
  title={Generalized gradient approximation made simple},
  author={Perdew, John P and Burke, Kieron and Ernzerhof, Matthias},
  journal={Physical review letters},
  volume={77},
  number={18},
  pages={3865},
  year={1996},
  publisher={APS}
}

@article{thompson2022lammps,
  title={LAMMPS-a flexible simulation tool for particle-based materials modeling at the atomic, meso, and continuum scales},
  author={Thompson, Aidan P and Aktulga, H Metin and Berger, Richard and Bolintineanu, Dan S and Brown, W Michael and Crozier, Paul S and In't Veld, Pieter J and Kohlmeyer, Axel and Moore, Stan G and Nguyen, Trung Dac and others},
  journal={Computer Physics Communications},
  volume={271},
  pages={108171},
  year={2022},
  publisher={Elsevier}
}

@article{batatia2025foundation,
  title={A foundation model for atomistic materials chemistry},
  author={Batatia, Ilyes and Benner, Philipp and Chiang, Yuan and Elena, Alin M and Kov{\'a}cs, D{\'a}vid P and Riebesell, Janosh and Advincula, Xavier R and Asta, Mark and Avaylon, Matthew and Baldwin, William J and others},
  journal={The Journal of chemical physics},
  volume={163},
  number={18},
  year={2025},
  publisher={AIP Publishing}
}

@article{schmidt2023machine,
  title={Machine-learning-assisted determination of the global zero-temperature phase diagram of materials},
  author={Schmidt, Jonathan and Hoffmann, Noah and Wang, Hai-Chen and Borlido, Pedro and Carri{\c{c}}o, Pedro JMA and Cerqueira, Tiago FT and Botti, Silvana and Marques, Miguel AL},
  journal={Advanced Materials},
  volume={35},
  number={22},
  pages={2210788},
  year={2023},
  publisher={Wiley Online Library}
}

@article{barros2026open,
  title={The Open Materials 2024 (OMat24) inorganic materials dataset and models},
  author={Barros-Luque, Luis and Shuaibi, Muhammed and Fu, Xiang and Wood, Brandon M and Dzamba, Misko and Gao, Meng and Rizvi, Ammar and Uyttendaele, Matt and Zitnick, C Lawrence and Ulissi, Zachary W},
  journal={Nature Computational Science},
  pages={1--11},
  year={2026},
  publisher={Nature Publishing Group US, New York}
}

@article{kaplan2025foundational,
  title={A foundational potential energy surface dataset for materials},
  author={Kaplan, Aaron D and Liu, Runze and Qi, Ji and Ko, Tsz Wai and Deng, Bowen and Riebesell, Janosh and Ceder, Gerbrand and Persson, Kristin A and Ong, Shyue Ping},
  journal={arXiv preprint arXiv:2503.04070},
  year={2025}
}

@article{batatia2025cross,
  title={Cross learning between electronic structure theories for unifying molecular, surface, and inorganic crystal foundation force fields},
  author={Batatia, Ilyes and Lin, Chen and Hart, Joseph and Kasoar, Elliott and Elena, Alin M and Norwood, Sam Walton and Wolf, Thomas and Cs{\u{A}}{\k{A}}nyi, G{\u{A}}{\k{A}}bor},
  journal={arXiv preprint arXiv:2510.25380},
  year={2025}
}

@article{evans1985nose,
  title={The nose--hoover thermostat},
  author={Evans, Denis J and Holian, Brad Lee},
  journal={The Journal of chemical physics},
  volume={83},
  number={8},
  pages={4069--4074},
  year={1985},
  publisher={American Institute of Physics}
}

@article{mccandler2026dynamic,
  title={Dynamic Ensembles of Phosphine-Stabilized Gold Nanoclusters},
  author={McCandler, Caitlin A and Sanwal, Disha and Rogal, Jutta},
  journal={arXiv preprint arXiv:2608.19404},
  year={2026}
}

@article{sun2025capturing,
  title={Capturing dynamic core reconstruction and ligand desorption of atomically precise Ag nanoclusters with machine learning force field},
  author={Sun, Fang and Tang, Qing},
  journal={Journal of the American Chemical Society},
  volume={147},
  number={50},
  pages={46279--46290},
  year={2025},
  publisher={ACS Publications}
}

@article{wang2025gaussian,
  title={Gaussian process approach to constructing transferable force fields for thiolate-protected gold nanoclusters},
  author={Wang, Yuchen and Samarasinghe, D Sulalith ND and Deng, Hao and Liu, Bin and Aikens, Christine M},
  journal={Journal of Chemical Information and Modeling},
  volume={65},
  number={8},
  pages={3892--3902},
  year={2025},
  publisher={ACS Publications}
}

@article{narwal2026collective,
  title={Collective Reaction--Surface Dynamics during Ligand Exchange in Atomically Precise Metal Nanoclusters},
  author={Narwal, Rishu and Tiwari, Vikas and Karmakar, Tarak},
  year={2026},
  journal={ChemRxiv}
}

@article{abdulhalim2015ag29,
  title={Ag29 (BDT) 12 (TPP) 4: a tetravalent nanocluster},
  author={AbdulHalim, Lina G and Bootharaju, Megalamane S and Tang, Qing and Del Gobbo, Silvano and AbdulHalim, Rasha G and Eddaoudi, Mohamed and Jiang, De-en and Bakr, Osman M},
  journal={Journal of the American Chemical Society},
  volume={137},
  number={37},
  pages={11970--11975},
  year={2015},
  publisher={ACS Publications}
}

@article{dong2021cu36h10,
  title={[Cu36H10 (PET) 24 (PPh3) 6Cl2] reveals surface vacancy defects in ligand-stabilized metal nanoclusters},
  author={Dong, Chunwei and Huang, Ren-Wu and Chen, Cailing and Chen, Jie and Nematulloev, Saidkhodzha and Guo, Xianrong and Ghosh, Atanu and Alamer, Badriah and Hedhili, Mohamed Nejib and Isimjan, Tayirjan T and others},
  journal={Journal of the American Chemical Society},
  volume={143},
  number={29},
  pages={11026--11035},
  year={2021},
  publisher={ACS Publications}
}

@article{bose2024concise,
  title={A concise guide to chemical reactions of atomically precise noble metal nanoclusters},
  author={Bose, Paulami and Kumaranchira Ramankutty, Krishnadas and Chakraborty, Papri and Khatun, Esma and Pradeep, Thalappil},
  journal={Nanoscale},
  volume={16},
  number={4},
  pages={1446--1470},
  year={2024},
  publisher={The Royal Society of Chemistry}
}

@article{acharya2025stable,
  title={Stable Dimer Intermediates during Intercluster Reactions of Atomically Precise Nanoclusters},
  author={Acharya, Swetashree and Roy, Jayoti and Roy, Diptendu and Pathak, Biswarup and Pradeep, Thalappil},
  journal={The Journal of Physical Chemistry C},
  volume={129},
  number={12},
  pages={5840--5850},
  year={2025},
  publisher={ACS Publications}
}

@article{grimme2010consistent,
  title={A consistent and accurate ab initio parametrization of density functional dispersion correction (DFT-D) for the 94 elements H-Pu},
  author={Grimme, Stefan and Antony, Jens and Ehrlich, Stephan and Krieg, Helge},
  journal={The Journal of chemical physics},
  volume={132},
  number={15},
  year={2010},
  publisher={AIP Publishing}
}

@article{goedecker1996separable,
  title={Separable dual-space Gaussian pseudopotentials},
  author={Goedecker, Stefan and Teter, Michael and Hutter, J{\"u}rg},
  journal={Physical Review B},
  volume={54},
  number={3},
  pages={1703},
  year={1996},
  publisher={APS}
}

@article{vandevondele2007gaussian,
  title={Gaussian basis sets for accurate calculations on molecular systems in gas and condensed phases},
  author={VandeVondele, Joost and Hutter, J{\"u}rg},
  journal={The Journal of chemical physics},
  volume={127},
  number={11},
  year={2007},
  publisher={AIP Publishing}
}

@article{hjorth2017atomic,
  title={The atomic simulation environment—a Python library for working with atoms},
  author={Hjorth Larsen, Ask and J{\o}rgen Mortensen, Jens and Blomqvist, Jakob and Castelli, Ivano E and Christensen, Rune and Du{\l}ak, Marcin and Friis, Jesper and Groves, Michael N and Hammer, Bj{\o}rk and Hargus, Cory and others},
  journal={Journal of Physics: Condensed Matter},
  volume={29},
  number={27},
  pages={273002},
  year={2017},
  publisher={IOP Publishing}
}

@article{martyna1992nose,
  title={Nos{\'e}--Hoover chains: The canonical ensemble via continuous dynamics},
  author={Martyna, Glenn J and Klein, Michael L and Tuckerman, Mark},
  journal={The Journal of chemical physics},
  volume={97},
  number={4},
  pages={2635--2643},
  year={1992},
  publisher={American Institute of Physics}
}

@article{yuan2026foundation,
  title={Foundation models for atomistic simulation of chemistry and materials},
  author={Yuan, Eric C-Y and Liu, Yunsheng and Chen, Junmin and Zhong, Peichen and Raja, Sanjeev and Kreiman, Tobias and Vargas, Santiago and Xu, Wenbin and Head-Gordon, Martin and Yang, Chao and others},
  journal={Nature Reviews Chemistry},
  volume={10},
  number={3},
  pages={212--230},
  year={2026},
  publisher={Nature Publishing Group UK, London}
}

@article{mo2025advances,
  title={Advances in machine learning applications for thiolate-protected metal nanoclusters with potential metallic core exploration},
  author={Mo, Xiwen and Zhang, Jing and Li, Yonghui and Zhang, Xiao-Dong},
  journal={Journal of Intelligent Medicine},
  volume={2},
  number={1},
  pages={44--63},
  year={2025},
  publisher={Wiley Online Library}
}

\end{document}